\documentclass{aa}  

\usepackage[colorlinks=true, linkcolor=blue, citecolor=blue, urlcolor=blue]{hyperref}
\usepackage{tabularx}
\usepackage{breqn}
\usepackage{float}

\usepackage{xcolor}
\usepackage{graphicx}
\usepackage{txfonts}
\usepackage{lipsum}
\usepackage{subcaption}       
\usepackage{lscape}           
\usepackage{placeins}          

\begin{document}

\title{The MPIfR-MeerKAT Galactic Plane Survey}
\subtitle{III. Six pulsar discoveries in the Galactic Centre region at $2.4$ GHz}
\titlerunning{MMGPS, six pulsar discoveries in the GC region}
\authorrunning{D. S. Pillay}

\author{
D.~S.~Pillay\inst{1}\corrauth{dpillay@mpifr-bonn.mpg.de} 
\and R.~S.~Wharton\inst{1}   
\and E.~D.~Barr\inst{1}  
\and D.~J.~Champion \inst{1}
\and I.~Rammala-Zitha\inst{1} 
\and  V.~Venkatraman Krishnan\inst{1}  
\and T.~C.~Abbott\inst{1} 
\and V.~Balakrishnan \inst{1,2} 
\and A. Basu \inst{3,1} 
\and M.~Berezina \inst{1} 
\and M.~C.~i~Bernadich \inst{5,1} 
\and D.~Bhatnagar \inst{1} 
\and S.~Buchner\inst{6} 
\and M.~Hoeft \inst{4} 
\and H.-R.~Kl\"ockner \inst{1} 
\and C.~König \inst{1} 
\and M.~Kramer \inst{1,7} 
\and Y.~K.~Ma \inst{1} 
\and S.A.~Mao \inst{1} 
\and Y.~P.~Men\inst{1,8} 
\and P.~V.~Padmanabh\inst{9,10,11} 
\and S.~Ranchod \inst{12,1} 
\and S.~Sengupta\inst{1} 
\and R.~Senzel\inst{1}
\and S.S.~Sridhar \inst{13} 
\and J.D.~Wagenveld \inst{1} 
\and O.~Wucknitz \inst{1}}

\institute{
Max-Planck-Institut für Radioastronomie, Auf dem Hügel 69, D-53121 Bonn, Germany
\and 
Center for Astrophysics, Harvard \& Smithsonian, 60 Garden Street, Cambridge, MA 02138, USA 
\and Deutsches Zentrum für Astrophysik, Postplatz 1, 02826 Görlitz, Germany
\and Thüringer Landessternwarte, Sternwarte 5, 07778 Tautenburg, Germany
\and INAF – Osservatorio Astronomico di Cagliari, Via della Scienza 5, I-09047 Selargius (CA), Italy
\and South African Radio Astronomy Observatory, Liesbeek House, River Park, Cape Town 7700, South Africa
\and Jodrell Bank Centre for Astrophysics, Department of Physics and Astronomy, The University of Manchester, Manchester M13 9PL, UK
\and Huazhong University of Science and Technology, 1037 Luoyu Road, Wuhan 430074, China
\and Fakultät für Physik, Universität Bielefeld, Postfach 100131, D-33501 Bielefeld, Germany
\and Max Planck Institute for Gravitational Physics (Albert Einstein Institute), 30167 Hannover, Germany
\and Leibniz Universität Hannover, 30167 Hannover, Germany
\and Astrophysics, Department of Physics, University of Oxford, Keble Road, Oxford, OX1 3RH, UK
\and SKA Observatory, Jodrell Bank, Lower Withington, Macclesfield, SK11 9FT, United Kingdom
}

\date{Received 28 July 2026 / Accepted 29 September 2026}

\abstract{In this paper, we report the discovery of six pulsars from a subset of the Max Planck Institute for Radio Astronomy MeerKAT Galactic plane Survey around the Galactic Centre (GC) at 2.4~GHz. All discoveries are isolated pulsars with spin periods between 214 and 740\,ms and dispersion measures (DMs) ranging from $530$ to $990\text{ pc\,cm}^{-3}$. One of the discoveries, PSR~J1742$-$2918, has a spin period of 224.33\,ms and a prominent scattering tail with a scattering timescale $\tau_{\rm 2.4GHz} = 92 \pm 6$\,ms, larger than that of any pulsar within $1\fdg2$ of Sagittarius A* (Sgr A*). The source has a DM of $530\text{ pc\,cm}^{-3}$ and is found at the edge of the Galactic Centre Lobe, a region where no pulsars have previously been reported. The observed scattering of three of the pulsars shows that scattering is not restricted to the innermost regions around Sgr A*, and can extend outwards to separations of at least 1$^\circ$. These discoveries demonstrate that observations at higher frequencies ($>$2\,GHz) are advantageous for pulsar searches in complex environments. However, the properties of the discoveries indicate that scattering remains a dominant limitation at low spin periods ($<200$\,ms) even at 2.4\,GHz. {}{}{}{}{}}


\keywords{stars: neutron -- pulsars: general -- Galaxy: center}

\maketitle
\nolinenumbers

\section{Introduction}\label{section:Intro}

Population estimates place as many as $\sim\!1000$ pulsars within the inner degree of the Galactic Centre \citep[GC;][]{2012ApJ...753..108W}, in line with expectations based on the high stellar density in this region and millisecond pulsar (MSP) interpretations of the observed excess of $\gamma$-ray emission \citep{2011JCAP...03..010A, Calore+2016}. The central molecular zone \citep[CMZ;][]{1996ARA&A..34..645M}, encompassing the inner $2^\circ\times2^\circ$ of the GC, contains an estimated $1.5\times10^{7}\,\mathrm{M}_{\odot}$ of gas and dust, and is responsible for $\sim$10\% of the star formation in the Galaxy \citep{2025ApJ...984..156B}. 

Detecting and characterising a population of pulsars in this region would provide key insights into star formation, stellar evolution,
magnetic fields and the interstellar medium in the central Galaxy \citep{Cordes+2002,Lorimer+2012,2017ApJ...835...29Y,2025MNRAS.540.2112O}. The inner 2 degrees of the GC have previously been searched as part of (1) wide-area, $\sim$1.5\,GHz Galactic plane surveys with single dish telescopes \citep{1996MNRAS.279.1235M,2001MNRAS.326..358E,2001MNRAS.328...17M,2010MNRAS.409..619K}, (2) targeted deep GC surveys in the inner $\sim$100\,pc around the central supermassive black hole Sagittarius A* (Sgr~A*) at higher frequencies ($\sim$2--84\,GHz) \citep{2000ASPC..202...37K,2004IAUS..218..133K,2006MNRAS.373L...6J,2009ApJ...702L.177D,2021ApJ...914...30L,2026A&A...706A.113D}, and (3) targeted searches of interesting individual sources like the compact source in the filament G359.0$-$0.2 \citep{2024ApJ...967L..16L}, the supernova remnant G0.9+0.1 \citep{Camilo+2009}, and the `Mouse' pulsar wind nebula \citep{Camilo+2002}.
Prior to this work, only 14 radio pulsars had been discovered, 10 of which have dispersion measures (DMs) greater than 500\,pc\,cm$^{-3}$, and could plausibly be associated with the GC. In contrast to the rest of the Galactic population of pulsars, the GC population exhibits significantly larger DMs, longer spin periods, and higher rotation measures (RMs; \citealt{2023MNRAS.524.2966A}). Most discoveries associated with the GC are concentrated along low Galactic latitudes and were found in targeted surveys at higher frequencies.

The apparent deficit of pulsar discoveries raises a key question:
Do pulsars in the GC remain largely undetected due to observational biases and selection effects, or has the population been overestimated? The dominant selection effect arises from propagation effects along the line of sight. Ionised and inhomogeneous structures cause severe dispersive smearing and scattering of radio pulses at traditional pulsar survey frequencies (1.5\,GHz and below). The deleterious effect of scattering can be mitigated by observing at higher frequencies, since pulse broadening ($\tau_s$) scales as $\tau_s \propto \nu^{-4}$. However, the typically steep radio spectra of pulsars \citep[spectral index $\alpha=-1.8(8)$;][]{Posselt+2023} impose a competing sensitivity cost: at higher observing frequencies, the reduced flux densities must be offset by substantially longer dwell times.

The discovery of PSR J1745$-$2900, a rare radio-loud magnetar within 0.1\,pc of Sgr~A* \citep{2013Natur.501..391E}, confirmed the presence of neutron stars in the proximity of Sgr~A*, and hinted at a hidden population of peculiarly emitting neutron stars. The measured pulse broadening time ($\tau_{1\rm{GHz}}~=~1300$\,ms) was several orders of magnitude less than previously expected \citep{2014ApJ...780L...3S}. Assuming this is caused by a thin screen, the distance between the source and the scattering screen is estimated to be $\sim$5.9\,kpc \citep{2014ApJ...780L...2B}, much farther from the GC region than expected. The main implication of this discovery is that scattering in the GC is spatially complex and need not be restricted to known structures in the GC. Furthermore, various other discoveries, including PSR~J1746$-$2829 \citep{2024MNRAS.527.3208W}, PSR~J1746$-$2850 \citep{2017MNRAS.468.1486D}, and  PSR~J1745$-$2910 \citep{2009ApJ...702L.177D}, exhibit magnetar-like behaviour with intermittent radio emission, long spin periods, flat spectra, and/or strong inferred magnetic fields. Therefore, it has been speculated that the extreme environment near the GC may encourage the formation of magnetars rather than ordinary pulsars \citep{2014ApJ...783L...7D}, and that their short lifetimes could explain the deficit of observed pulsars.

The paucity of detections, the unusual properties of the known GC pulsars, and advances in radio instrumentation motivate renewed searches. As part of the Max Planck Institute for Radio Astronomy MeerKAT Galactic plane Survey \citep[MMGPS;][]{2023MNRAS.524.1291P} at S-band, we defined a sub-survey within the $359\fdg3 < \ell < 1^{\circ}$, $-1^\circ < b < 1^{\circ}$ region. Here we report the results of the pulsar search within the inner 1.2 degrees around Sgr~A$^*$ at 2.4\,GHz. The sensitivity attainable with the MeerKAT telescope, its wide-field beam-forming capabilities, and the S-band receivers (with a large observing bandwidth of 1.75\,GHz centred at 2.62\,GHz) enable a search for faint, distant pulsars across a large area of the sky.
A similar study with historic surveys conducted with single-dish telescopes at higher frequencies would have been more time-consuming, as the beam size would be much smaller. For example, achieving an equivalent sky coverage with the Green Bank Telescope's $5\farcm8$ full width at half maximum beam at 2\,GHz would require 10 times more pointings than this survey. Therefore, in previous surveys, restrictions in observing time were offset by prioritising sky coverage, with targeted surveys around Sgr~A* and particular locations of interest. Additionally, Galactic plane surveys at $\sim$1.5\,GHz mostly found pulsars foreground to the GC, and barely inform scattering models of the surrounding few degrees of Sgr~A*. The MeerKAT telescope \citep{2016mks..confE...1J} enables a search with sensitivity comparable to that of previous deep targeted surveys and sky coverage comparable to that of $\sim$1.5\,GHz Galactic plane surveys. The uniform sensitivity across a previously heterogeneously surveyed region provides an unbiased probe of the pulsar population, enabling a direct test of whether the missing GC population is due to propagation effects or previous survey biases.

The structure of the paper is as follows. In Section \ref{section:observations}, we describe the observational setup, sensitivity limits towards scattered pulsars with such a setup, and the search procedure. In Section \ref{section:results}, we present the discoveries, their properties and preliminary results from additional observations. In Section \ref{section:Discussion}, we discuss the implications of these discoveries in the context of the GC and GC searches. Lastly, we conclude in Section \ref{section:conclusions}.

\section{Observations and data reduction}\label{section:observations}
\begin{figure*}[!t]
   \centering
    \includegraphics[width=1\linewidth]{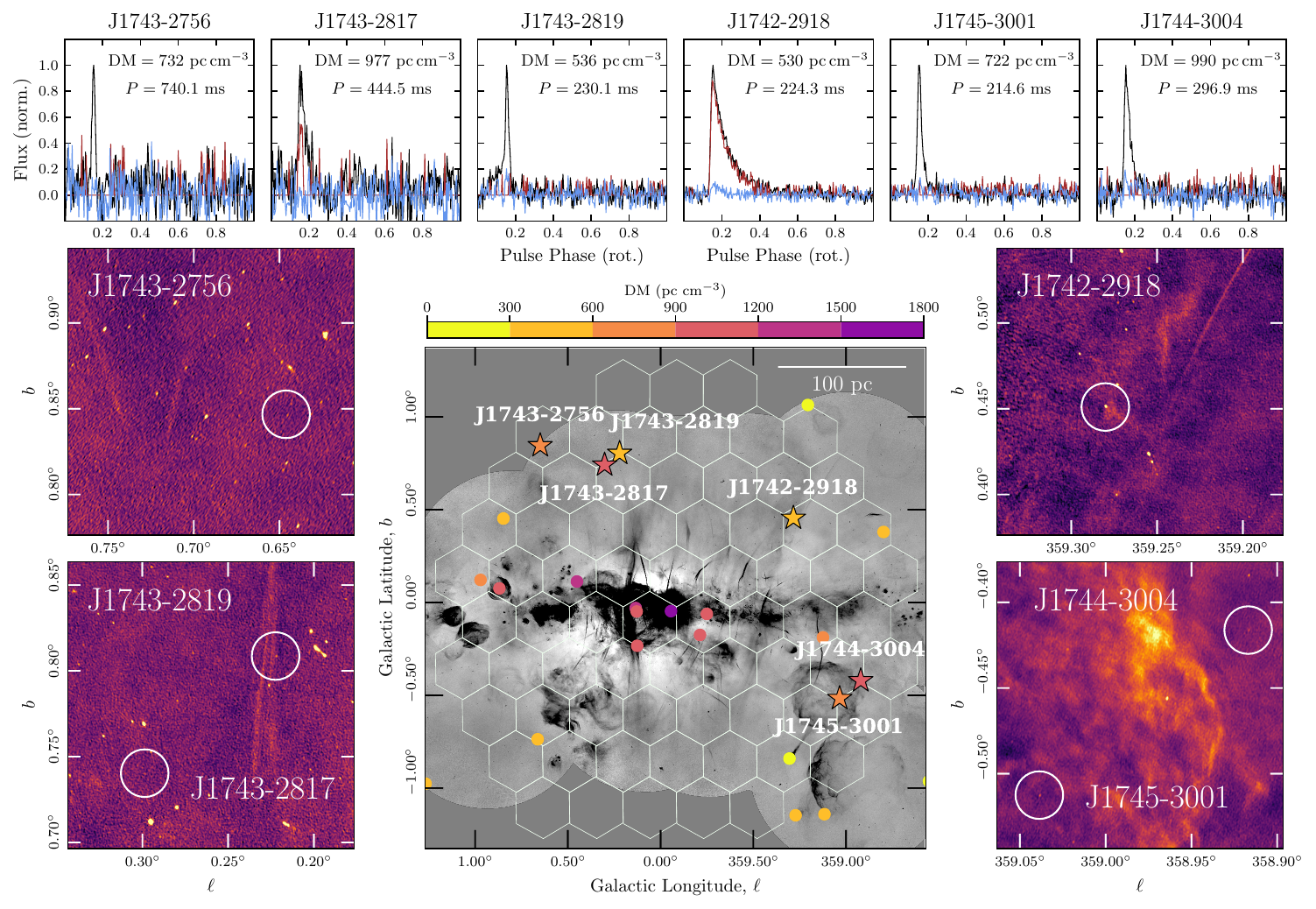}
    \caption{Our survey region with discoveries overplotted. \textit{Middle panel:} Grid of 2.4~GHz survey pointings overlaid on the MeerKAT 1.28~GHz L-band mosaic of the GC \citep{2022ApJ...925..165H}. White hexagonal boxes show each pointing's sky coverage, tiled with 480 beams. Pulsars in the field are coloured by DM, with discoveries shown as stars and previously known pulsars as dots. \textit{Side panels:} $10 \arcmin \times 10\arcmin$ total-intensity images from our 2.4~GHz data. They show the environments of each discovery (marked with a white circle). \textit{Top panels:} Integrated pulse profile. The black, blue, and red lines represent the total intensity, circular polarisation, and linear polarisation, respectively.}
    \label{Fig:tiling}
\end{figure*}

MMGPS is a fully commensal time-domain and full-Stokes imaging survey, so both time-domain pulsar search data and interferometric visibilities are recorded for each of our survey pointings. 
The details of the MMGPS S-band survey setup and data processing are described in \citet{2023MNRAS.524.1291P}, and summarised here. This survey was carried out with the MeerKAT radio telescope with the S-band receivers using the S1 configuration \citep[1968-2843\,MHz;][]{2018IAUS..337..175B}, with a total bandwidth of 875\,MHz. The data used in this work were obtained in August 2025, and comprise seventy 21-min pointings. The band was split into 1024 channels with a time resolution of 149.80\,$\mu$s. We used, on average, the inner 40 core antennas of the array to synthesise 480 tied-array beams per pointing using the Filterbank BeamFormer User Supplied Equipment (FBFUSE) backend \citep{2018IAUS..337..175B} and recorded the total intensities of each beam with the Accelerated Pulsar Search User Supplied Equipment (APSUSE) backend \citep{2018IAUS..337..175B}. The beams (with an angular resolution of $\sim$31.5$''$) are overlapped at the 50\% power level of the coherent beam, and arranged in a regular hexagonal bounding box aligned in Galactic coordinates with a 
circumradius of $10\arcmin$. 
The hexagonal beam tiling covers $\Omega_1 \approx 0.072~{\rm deg}^2$ per pointing, giving a total sky coverage of $\Omega \approx 5.1~{\rm deg}^2$ for the full survey.
Figure~\ref{Fig:tiling} shows the pointings overlaid on the MeerKAT 1.28~GHz continuum image of the GC region from \citet{2022ApJ...925..165H}.

\begin{figure}[hbt!]
   \centering
   \includegraphics[width=\hsize]{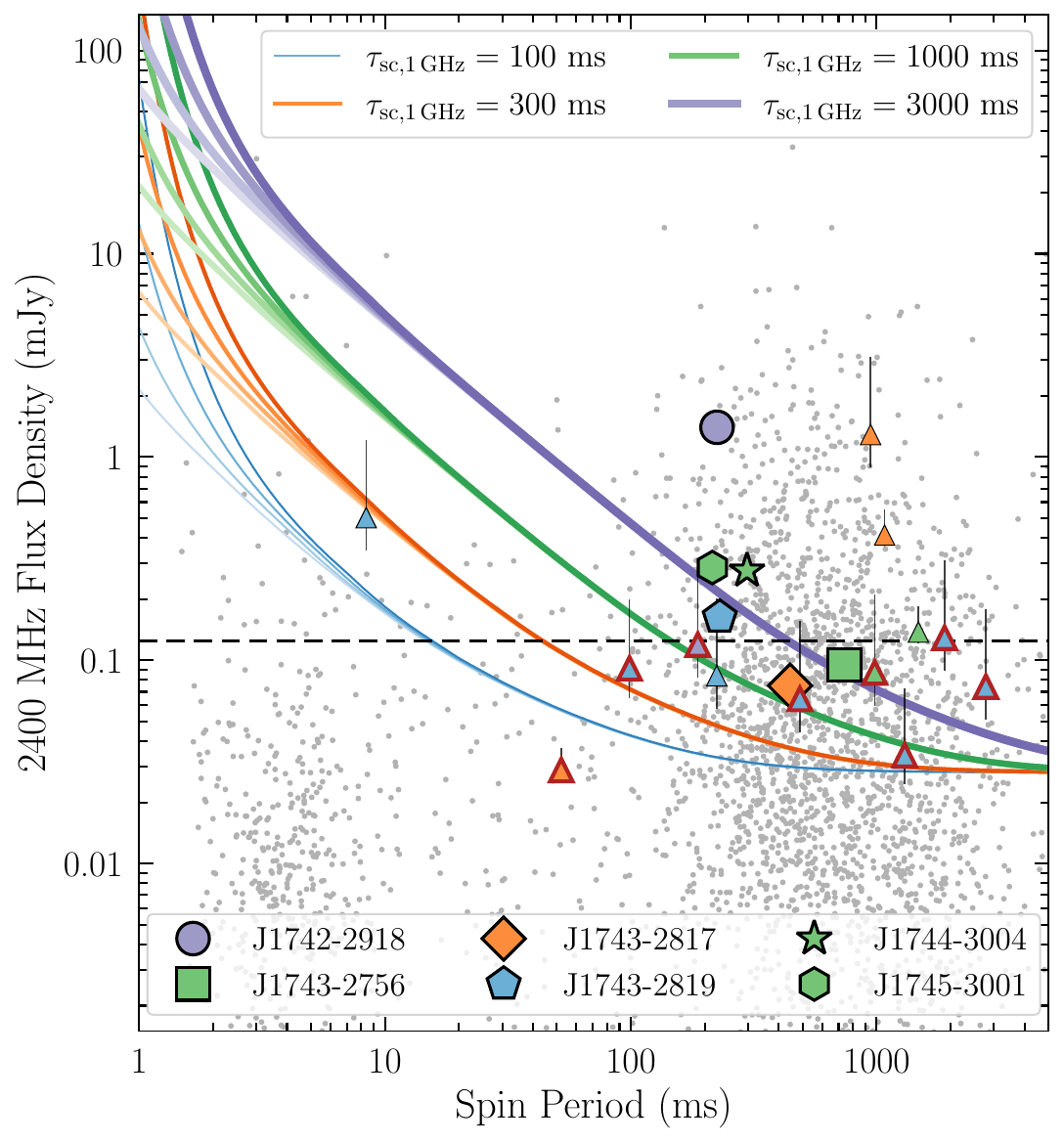}
      \caption{Sensitivity curves for our 2.4~GHz GC search. The coloured lines denote the $10\sigma$ detection threshold at 2.4~GHz for an isolated pulsar over a range of spin periods. The sensitivity curves are shown for four different 1~GHz scattering times (scaled to 2.4~GHz as $\tau_{\rm sc} \propto \nu^{-4}$) and four different DMs (${\rm DM} = \{500,\,1000, \,1500, \,2000\}~{\rm pc~cm}^{-3}$), where differences are visible at low spin periods. The new pulsar discoveries are shown as large markers with colour indicating the closest scattering time or scattering upper limit. The triangle points are previously known pulsars that are (black outline) or are not (red outline) re-detected in our survey. The grey points are known Galactic pulsars from the ATNF catalogue \citep{2005AJ....129.1993M} placed at the distance of the GC and scaled to 2.4~GHz with a fixed spectral index of $\alpha = -1.8$. The dashed black line gives the $5\sigma$ flux density limit for detecting a point source in one of our images.}
      
      \label{Fig:sensitivity2}
\end{figure}

\subsection{Survey sensitivity}\label{Appendix:sensitivity} 

A common expression for calculating the detection limit of a pulsar 
periodicity search is 

\begin{equation}
    S_{\rm min} = \frac{({\rm S/N})_{\rm min} T_{\rm sys}}
                       {G \sqrt{n_{\rm p}\, {\rm BW}\, T_{\rm obs}}}
                  \sqrt{\frac{\delta_{\rm obs}}{1-\delta_{\rm obs}}}
\end{equation}

where $({\rm S/N})_{\rm min}$ is the minimum signal-to-noise ratio, 
$T_{\rm sys}$ is the system temperature, $G$ is the telescope gain, 
$n_{\rm p}$ is the number of polarisations summed, ${\rm BW}$ is the 
bandwidth, $T_{\rm obs}$ is the total integration time, and 
$\delta_{\rm obs} = W_{\rm obs}/P_{\rm spin}$ is the observed pulse 
duty cycle \citep{Lorimer+2012}. While adequate for most 
pulsar searches where $W_{\rm obs} \ll P_{\rm spin}$, it is not  appropriate for searches where scattering may broaden the pulse width  to $W_{\rm obs} \gtrsim P_{\rm spin}$. Instead, we followed the procedure of \citet{Cordes2007} and constructed the observed pulse  shape for a simple intrinsic pulse distorted by the effects of scattering, intra-channel smearing, and time sampling.  We then calculated the Fourier transform of the observed pulse shape and optimally summed the harmonics. The sensitivity could then be expressed as

\begin{equation}\label{eqn2}
    S_{\rm min} = \frac{({\rm S/N})_{\rm min} T_{\rm sys}}
                       {G \sqrt{n_{\rm p}\, {\rm BW}\, T_{\rm obs}}}
                  \frac{1}{h_{\Sigma}(P_{\rm spin}, {\rm DM}, \tau_{\rm sc})}
\end{equation}

where

\begin{equation}
    h_{\Sigma}(P_{\rm spin}, {\rm DM}, \tau_{\rm sc}) = N_{\rm h}^{-1/2} \sum_{j=1}^{N_{\rm h}}\left|\tilde{f}_j \right|
\end{equation}

is the harmonic sum of the magnitudes of the Fourier amplitudes of the pulse shape at the optimal number of harmonics $N_{\rm h}$.  

Figure~\ref{Fig:sensitivity2} shows the $({\rm S/N})_{\rm min} = 10$ sensitivity curves for our periodicity search (Eq.~\ref{eqn2}) 
to isolated pulsars (or binary pulsars that have had orbital motion completely removed) for a range of different DMs and pulse broadening times. 
Following \citet{2023MNRAS.524.1291P}, we took $G = 1.92~{\rm K~Jy}^{-1}$ for the total gain of the inner 40 antennas, a system temperature of $T_{\rm sys} = 24~{\rm K}$, a bandwidth of ${\rm BW} = 875~{\rm MHz}$, and an observing time of $T_{\rm obs} = 2160~{\rm s}$, and summed $n_{\rm p} = 2$ polarisations.

For simplicity, we assumed that all pulsars have an intrinsic duty cycle of $W_{\rm int} / P_{\rm spin} = 0.03$. Our six discoveries are labelled (and coloured to correspond to the sensitivity curve that is the closest match to the observed pulsar scattering time), and other known pulsars in the survey region are shown as triangles.  

\subsection{Search procedure}
While recording coherent beam intensities, we subtracted the incoherent beam power (similar to the autocorrelation subtraction demonstrated in \citealt{2018ApJ...864..160R}), thereby significantly reducing the contribution of instrumental red noise and local radio frequency interference (RFI) sources to the power spectrum and greatly improving sensitivity towards long-period pulsars. Full details will be presented in future work.

The standard search pipeline uses the \texttt{PulsarX filtool}\footnote{\url{https://github.com/ypmen/PulsarX}\label{fn:psrx}} \citep{2023A&A...679A..20M} application for RFI excision, \texttt{Peasoup}\footnote{\url{https://github.com/ewanbarr/peasoup}} for accelerated pulsar searching, \texttt{PulsarX's psrfold_fil}$^{\ref{fn:psrx}}$ for folding candidates, \texttt{PICS} \citep{2014ApJ...781..117Z} for candidate classification and \texttt{CandyJar}\footnote{\url{https://github.com/vivekvenkris/CandyJar}} for visual candidate inspection. We searched over a DM range of 0 to 3000\,pc\,cm$^{-3}$ with step-size computed from \texttt{Presto's} \texttt{DDPlan} \citep{2011ascl.soft07017R}. This dedispersion plan is divided into three sub-ranges with increasing step sizes. Between 0 and 977.5\,pc\,cm$^{-3}$, a step size of 0.5\,pc\,cm$^{-3}$ is used (1955 trials); between 977.5 and 
1668.5\,pc\,cm$^{-3}$, the step size doubles to 
1.0\,pc\,cm$^{-3}$ (691 trials); and above this, a step 
size of 2.0\,pc\,cm$^{-3}$ is used (666 trials). The diagonal DM of the search is 161\,pc\,cm$^{-3}$, where the dispersion smearing across an individual frequency channel equals one time sample. We searched for accelerations between $\pm 25\text{ ms}^{-2}$ with a tolerance of 1.11. This tolerance is the smearing of an accelerated signal at a pulse width equivalent to the time resolution (149.80\,$\mu$s). We selected all candidates above a spectral S/N of 8.5 or the top 1000 candidates per beam, whichever was fewer. These candidates were subject to a multi-beam candidate filter\footnote{\url{https://github.com/prajwalvp/candidate_filter}} before folding a maximum of 50 candidates per beam. The final list for manual inspection ranges between 100 and 200 candidates per observation. 

\subsection{Image processing}
\label{ssec:img_proc}
The visibility data are calibrated with the custom-built MMGPS calibration and imaging pipeline (A.~Basu et al., in prep) that uses CASA tools \citep{casa2022} for most calibration and data manipulation tasks, \texttt{tricolour}\footnote{\url{https://github.com/ratt-ru/tricolour}} \citep{Hugo2022} for flagging, and \texttt{WSClean} \citep{offringa2014} for imaging.  The end result of the pipeline is a calibrated full-Stokes dataset and total intensity images of each pointing.  Total intensity images are made for 8 sub-bands and then weighted by noise level and combined into a single full-band image.  For this project, we only processed the four pointings that contain our six new pulsar discoveries. Three of these fields have noise levels of $\sigma \approx 20~\mu {\rm Jy\,beam}^{-1}$ while the fourth has a slightly higher noise level of $\sigma \approx 35~\mu{\rm Jy\,beam}^{-1}$. The typical half-power beam width of the synthesised beam is $\theta \approx 5\arcsec \times3\arcsec$. A more detailed image domain analysis of all the pointings in the survey region will be presented in future work.

For each of our pulsar discovery pointings, we used the MMGPS source-finding pipeline (Wagenveld et al., in prep) to identify and characterise all point sources in the total intensity image.  This pipeline uses a multi-pass strategy of iterative background modelling with BANE \citep{Hancock2018} and source extraction with PyBDSF \citep{Mohan2015} to find and measure the parameters of compact sources even in the complex environment of the Galactic plane. Once the pulsar positions were determined, we could look for counterparts at 1.28~GHz using the MeerKAT GC L-band mosaic \citep{2022ApJ...925..165H}, which overlaps significantly with our survey region.  This allowed us to measure (or set limits to) the spectral index of each of our sources from 1.28 to 2.4~GHz.

In addition to total intensity measurements, we also made maps of both the linear and circular polarised emission.  The circular polarisation maps were made in the same way as the total intensity images but with the Stokes V data.  To make the linear polarisation maps, we first made Stokes Q and U images for 896 channels across the band.  We then combined the images into a data cube with Q and U values at every image pixel for 896 frequency channels and performed RM Synthesis \citep{Brentjens+2005} using the RM-Tools task \texttt{rmsynth3d} \citep{VanEck+2026}.  From this, we generate a map of the peak linearly polarised flux at each pixel as well as the corresponding RM of that peak.

\section{Results}\label{section:results}
\subsection{General pulsar properties}

In our survey, we discovered six new pulsars (Table~\ref{Tab:Discovery_props}). The pulsars are all isolated (non-accelerated) and have spin periods in the range $P_{\rm spin} = 214 - 740$\,ms. The measured DMs range between $530$ and $990~{\rm pc\,cm}^{-3}$ and Galactic electron density models place them at distances between 4 and 18.6\,kpc \citep{Cordes+2002, 2017ApJ...835...29Y, Ocker+2026}.  NE2025, the most recent Galactic electron density model, places all of these new pulsars at distances of $D \gtrsim 7\,{\rm kpc}$ and four of them at $D \gtrsim 12\,{\rm kpc}$. Given the uncertainties in such estimates, it is plausible that all six of these pulsars reside in the GC.  Curiously, all six pulsars have Galactic latitudes $\left| b\right| > 0\fdg4$ and none is closer than $0\fdg8$ from Sgr~A*.

The left and right subpanels of Figure \ref{Fig:tiling} show $10\arcmin \times 10\arcmin$ cutout images at 2.4\,GHz around each discovery, where we identify likely associated point sources for each. PSR~J1742$-$2918 (J1742$-$2918 hereafter) lies at the edge of the Galactic Centre Lobe (GCL; \citealt{1984Natur.310..568S}), a 1$^\circ$ elliptical bubble of emission seen in the upper middle region of the 1.28~GHz MeerKAT GC L-band mosaic \citep{2022ApJ...925..165H}. J1742$-$2918 seems to be associated with a cometary radio source that could be a pulsar wind nebula.  Interestingly, the direction of this radio tail is nearly perpendicular to the GCL and resides just below a very prominent non-thermal filament that extends up along the outer edge of the lobe.  
PSR~J1743$-$2819 coincides with a double non-thermal filament structure, adding to the growing number of such associations \citep{2022MNRAS.517..294Y,2024ApJ...967L..16L}. There are also a few wispy filaments near PSR~J1743$-$2756, although the association is much more tenuous. PSR~J1745$-$3001 and PSR~J1744$-$3004 are found in the vicinity of the supernova remnant SNR~G359.1$-$05. The images also provide independent estimates of position, flux density, spectral index, and polarisation properties, listed in Table~\ref{Tab:Discovery_props}. 
Lastly, a search for multiwavelength counterparts was conducted in $\gamma$-rays, in the fourth \textit{Fermi} Large Area Telescope catalogue \citep{2020ApJS..247...33A}, and in X-rays - in the fifth XMM-Newton
serendipitous source catalogue\footnote{\url{http://xmmssc.irap.omp.eu/Catalogue/5XMM-DR15/5XMM_DR15.html}}.  We find no $\gamma$-ray source coincident with any of the pulsars, but the bright extended emission in the GC can make point source detection difficult \citep{Clark+2025}. We found no coincident sources for five of the six discoveries. J1742$-$2918 may be coincident with an X-ray source, as discussed in Section \ref{section:4.1}.

\begin{table*}[!ht]
	\centering
	\caption{Properties of the six discoveries from the MMGPS-S survey.}
	\label{Tab:Discovery_props}
         \begin{tabular}{lllllll}
	\hline
    PSR &J1742$-$2918&J1743$-$2756&J1743$-$2817&J1743$-$2819&J1744$-$3004&J1745$-$3001\\
        \hline
        \multicolumn{7}{c}{Time domain parameters} \\
        \hline
  RA (J2000) &17:42:07.97$^*$&17:43:52.31$^{+0.04}_{-0.15}$&17:43:27.37$^{+0.04}_{-0.04}$&17:43:00.61$^{+0.04}_{-0.04}$&17:44:39.23$^*$&17:45:19.61$^{*}$ \\
        Dec. (J2000) &$-$29:18:46.40$^*$&$-$27:56:34.0$_{-2.5}^{+0.5}$& $-$28:17:40.60$^{+1.0}_{-0.5}$&$-$28:19:24.80$^*$&$-$30:04:38.30$^*$&$-$30:01:25.25$^{*}$\\
        Gal. longitude ($^\circ$) &359.28&0.64&0.2986&0.22&358.92&359.04\\
        Gal. latitude ($^\circ$)&0.45&0.85&0.74&0.81&$-$0.42&$-$0.51\\
        P (ms) &224.33&740.08&444.52&230.12&296.94&214.63\\
        DM (pc\,cm$^{-3}$ ) &530(4)&732(6)&977(8)&536(12)&990(5)&722(2)\\
        D$_{\rm NE2001}$  (kpc) & 6.2 & 10.6 & 13.5 & 7.1 & 12.5 & 9.8\\
        D$_{\rm NE2025}$ (kpc)  & 7.0 & 13.0 & 17.5 & 7.6 & 14.1 & 12.0 \\
        D$_{\rm YMW16}$ (kpc)   & 4.5 & 14.9 & 18.6 & 7.5 & 8.3 & 5.1 \\
        $\Delta \theta_{\rm{GC}}$ (degrees) & 0.83 & 1.13 & 0.86 & 0.90 & 1.09 & 1.02 \\
        Pepoch (MJD) &60895.74&60903.59&60895.62&60894.73&60894.65&60903.61\\
        S/N &44.5&14.7&12.4&11.8&18.7&23.1\\
        RM (rad m$^{-2}$) &$-$1533(2)&-&$-$306(59)&-&-&-\\
        L/I&0.93(1)&-&0.56(6)&-&-&-\\
        |V|/I &0.10(1)&-&0.09(6)&-&-&-\\
        $\tau_{2.4\rm GHz} (\rm ms)$ &92 (6)&<31.8&<9.4&3 (2)&30 (6)&23 (4)\\ 
        \hline 
\multicolumn{7}{c}{Image domain parameters} \\
        \hline 
        RA (J2000)   & 17:42:07.889(2) & 17:43:52.32(5) & 17:43:27.40(3) & 17:43:00.57(3) & 17:44:39.25(3) & 17:45:19.60(2) \\
        Dec. (J2000) &$-$29:18:45.59(4) &$-$27:56:36.9(1) &$-$28:17:40.9(5) &$-$28:19:25.8(3) &$-$30:04:39.2(2) &$-$30:01:26.3(1) \\
        $S_{2.4~{\rm GHz}}~(\mu \rm Jy)$  & 1406 (55)  & 84 (27) & 88 (34) & 164 (49) & 291 (57) & 279 (51) \\
        $S_{1.28~{\rm GHz}}~(\mu \rm Jy)$ & 2253 (49)  & $\lesssim$160 & 90 (30) & 222 (63) & 336 (41) & 364 (52) \\
        $\alpha_{1.28/2.4}$   & $-0.6$ (0.1) & $\gtrsim -1$ & 0.0 (0.8) & $-0.5$ (0.7) & $-0.2$ (0.4) & $-0.4$ (0.4)\\
        \hline
        \end{tabular}

        \tablefoot{From the time-domain data, we list the current best position (RA and Dec from localisation using \texttt{SeeKAT}), the spin period (P), dispersion measure (DM), and distance derived using the NE2001 \citep[$D_{\rm NE2001}$;][]{Cordes+2002}, NE2025 \citep[$D_{\rm NE2025}$;][]{Ocker+2026}, and YMW16 \citep[$D_{\rm YMW16}$;][]{2017ApJ...835...29Y} electron density models. Positional uncertainties are the 2$\sigma$ errors output by \texttt{SeeKAT}, except for pulsars marked with an asterisk (*), where for high S/N localisations, the SeeKAT software fails to provide any uncertainties (as it is likely well within a pixel). In these cases, we report the conservative uncertainty as the resolution of the input PSF of 0.5$''$. Furthermore, the haversine distance between Sgr~A* and the discoveries ($\Delta\theta_{\rm{GC}}$), discovery epoch (Pepoch), the signal-to-noise ratio (S/N) as observed in the discovery epoch, rotation measures, linear and circular polarisation fractions, and scattering timescales at 2.4\,GHz are listed. Upper limits on the scattering time are set by the pulse widths. The image domain positions and 2.4~GHz flux densities are from fits to our MMGPS-S images.  The 1.28~GHz flux densities are from the \citet{2022ApJ...925..165H} GC map.}
\end{table*}

\subsection{Follow-up localisation and polarimetry}
Two follow-up observations were conducted (see Table \ref{Tab:observations} for details) with the full array of the MeerKAT telescope, one using the APSUSE backend to localise the discoveries and the other with the Pulsar Timing User Supplied Equipment (PTUSE) backend  \citep{2020PASA...37...28B} to investigate their polarimetric properties and estimate their scattering timescales.

Precise positions were determined for each discovery using follow-up 64-antenna, 21-minute, 64-beam APSUSE observations overlapping at the 70\% power level. We used the tied-array beam-localisation software \texttt{SeeKAT}\footnote{\url{https://github.com/BezuidenhoutMC/SeeKAT}} \citep{2023RASTI...2..114B}, which uses the S/Ns of detected pulsars across multiple beams, in addition to the point spread functions (PSFs), to perform a maximum-likelihood estimation of the pulsar position. We determined the PSF using the $\texttt{Mosaic}$\footnote{\url{https://github.com/wchenastro/Mosaic}} \citep{2021JAI....1050013C} software package, using the observing setup, observation midpoint date and time, and the observing frequency. For bright, high S/N pulsars where \texttt{SeeKAT} returned error bars consistent with zero, we quote the resolution of the PSF (0.5$''$) as the 2$\sigma$ uncertainty. The figures in Appendix \ref{section:loc} show beam tilings for the discovery and follow-up MeerKAT APSUSE observations, and the localised positions are quoted in Table \ref{Tab:Discovery_props}. These positions are consistent with coincident point source positions from the image domain (as seen at the bottom of Table \ref{Tab:Discovery_props}).

The polarimetric properties of the discoveries were investigated using full-Stokes PTUSE follow-up observations, now centred on the localised positions. After folding the native-resolution data for each pulsar with $\texttt{DSPSR}$ \citep{2011PASA...28....1V}\footnote{\url{https://dspsr.sourceforge.net/}} with the discovery DM, period epoch and period, we optimised the period and DM using \texttt{pdmp}. Thereafter, we used \texttt{PSRCHIVE's pac}\footnote{\url{https://psrchive.sourceforge.net/index.shtml}} \citep{2012AR&T....9..237V} routine to perform both polarimetric and flux calibration. The \texttt{rmfit} routine from \texttt{PSRCHIVE} was used to estimate the RM induced by the intervening magnetised ISM. The routine searches for the best RM within a range of values and maximises the fraction of linear polarisation. If significant, the best RM was used to correct the polarisation position angle (PPA) for the induced Faraday rotation. Thereafter, we plot the linearly and circularly polarised integrated profiles in Figure \ref{Fig:tiling}.

\subsection{Scattering analyses}
We measured the scattering timescales at each frequency sub-banded profile using a Markov chain Monte Carlo (MCMC) fit encoded in the \texttt{SCAMPI}\footnote{\url{https://github.com/pulsarise/SCAMP-I}} software suite \citep{2021MNRAS.504.1115O}. The scattered pulse profile was modelled as a single Gaussian component convolved with an exponential function, and the scattering material was assumed to be a thin-screen model with isotropic scattering properties \citep{2017MNRAS.470.2659G}. In the MCMC, we fitted for the amplitude, mean, standard deviation of the Gaussian, $\tau$, and any DC offset of the profile baseline independently for each of the eight sub-bands per pulsar. The PTUSE data profiles are averaged to 128 bins and 1 sub-integration. The scattering fits for four of the six pulsars are shown in Appendix \ref{section:scatter}, with significant scattering observed for J1742$-$2918 and J1744$-$3004. Upper limits are derived for the remaining two pulsars (J1743$-$2756 and J1743$-$2817) from the pulse widths. 

\begin{figure}[h!]
   \centering
   \includegraphics[width=\columnwidth]{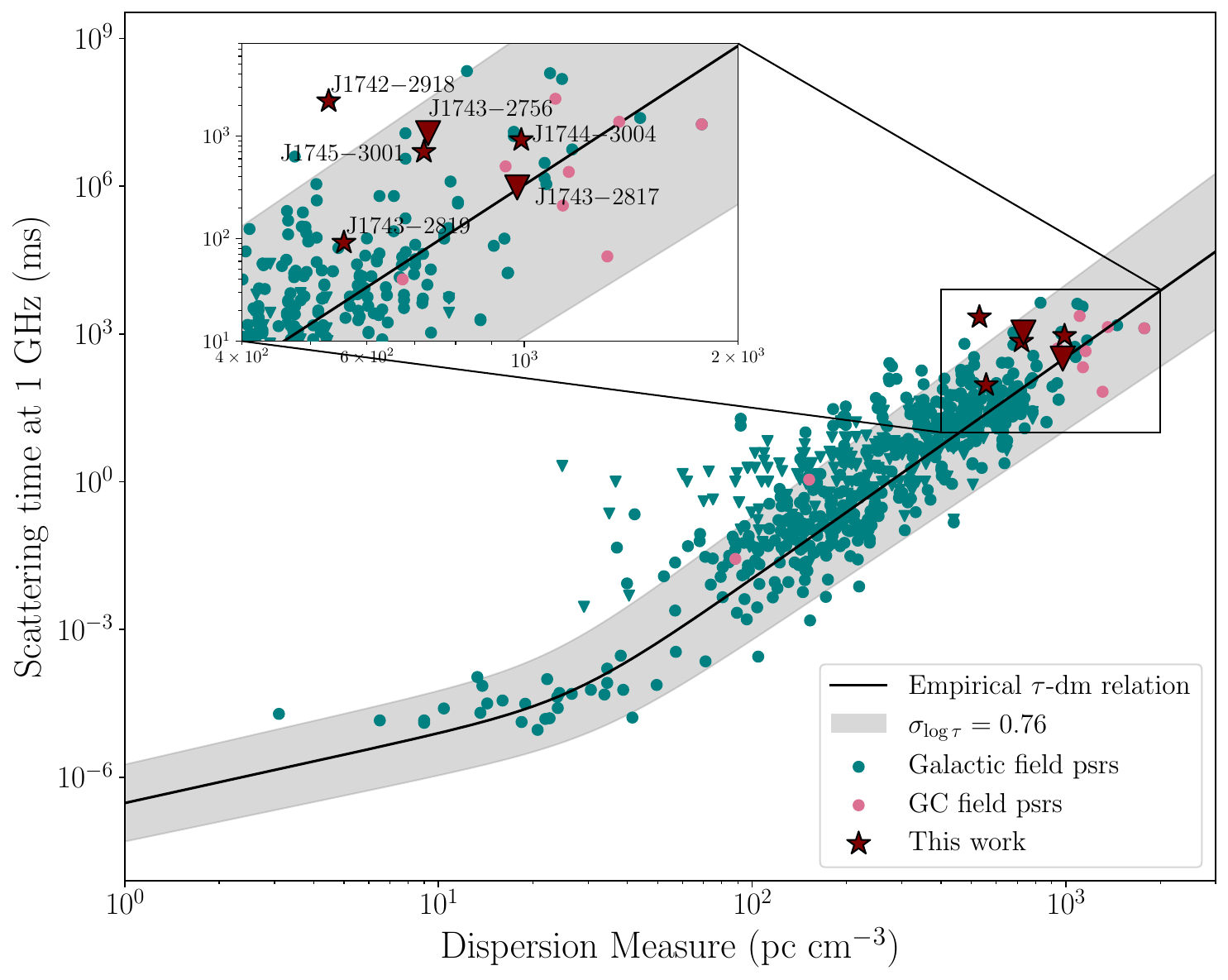}
      \caption{Scattering timescale ($\tau$) in milliseconds at 1 GHz vs the DM for Galactic pulsars from different data sources. $\tau$ has been scaled to 1 GHz assuming  $\tau \propto \nu^{-3.71}$ for J1742$-$2918, and $\tau \propto \nu^{-4.0}$ for the remaining five pulsars. Upper limits are denoted as downward-facing triangles. The black line  shows the best-fit empirical $\tau$--$\mathrm{DM}$ relation from \citet{2016arXiv160505890C}, where $\hat{\tau}_{\textrm DM}=2.98 \times 10^{-7} \textrm{ms}\,\textrm{DM}^{1.4}(1+3.55\times10^{-5}\,\textrm{DM}^{3.1})$. The grey shaded region shows the $\pm1\sigma_{\text{log} \tau}$ scatter. Galactic field pulsars are shown as teal points and are a concatenated list from \citet{Cordes+2002}, \citet{2004ApJ...605..759B}, \citet{2013ApJ...772...50N}, \citet{2014AAS...22311402L}, \citet{2015ApJ...804...23K}, \citet{2021MNRAS.504.1115O}, and \citet{2024ApJ...974...10O}. Pulsars previously found in the GC region are shown as pink points, and our discoveries from this work are shown in maroon.
         \label{Fig:Tau_dm}}
\end{figure}

All scattering measurements are shown on the $\tau$--$\mathrm{DM}$  plot in Figure \ref{Fig:Tau_dm} as maroon points. The 2.4\,GHz scattering timescales for the discovered pulsars range from 3\,ms to 92\,ms (see Table \ref{Tab:Discovery_props}). In the  $\tau$--$\mathrm{DM}$ plane (see Figure \ref{Fig:Tau_dm}), our discoveries populate the upper right region, consistent with previous scattering properties of GC pulsars (shown as pink points). All discoveries exhibit higher scattering than expected from empirical relations \citep{2004ApJ...605..759B,2016arXiv160505890C}. PSR~J1742$-$2918 is three orders of magnitude larger than these predictions, suggesting that there could be foreground H\,{\sc ii} regions, as demonstrated in PSR~J1819$-$1114 \citep{2024ApJ...974...10O}.

\section{Discussion}\label{section:Discussion}

\subsection{J1742$-$2918: A highly scattered pulsar at the edge of the Galactic Centre Lobe}\label{section:4.1}

J1742$-$2918 appears along the line of sight to the western edge of the GCL, a 1$^{\circ}$  elliptical bubble identified by concentric shells of mid-IR, radio continuum, optical, and recombination-line emission at positive Galactic latitude \citep{1984Natur.310..568S}. 
The origin and location of the GCL are still debated \citep{2003ApJ...582..246B,2010ApJ...708..474L,2019PASJ...71...80N,2024ApJ...969...42H} with some studies suggesting that it arises from the GC and is related to the activity surrounding Sgr~A* \citep{2003ApJ...582..246B} or due to star formation in the CMZ \citep{2010ApJ...708..474L}.  More recent studies suggest a foreground origin, implied by a discrepancy in the velocities of the detected thermal ionised gas in the GCL with other objects in the GC \citep{2019PASJ...71...80N} and evidence of thermal absorption \citep{2024ApJ...969...42H}. Furthermore, \citet{Anderson+2024} suggested that the GCL has properties consistent with those of an H\,{\sc ii} region located $\sim$2\,kpc from the Sun, far from the GC region.  

\begin{figure}
    \centering
    \includegraphics[width=\linewidth]{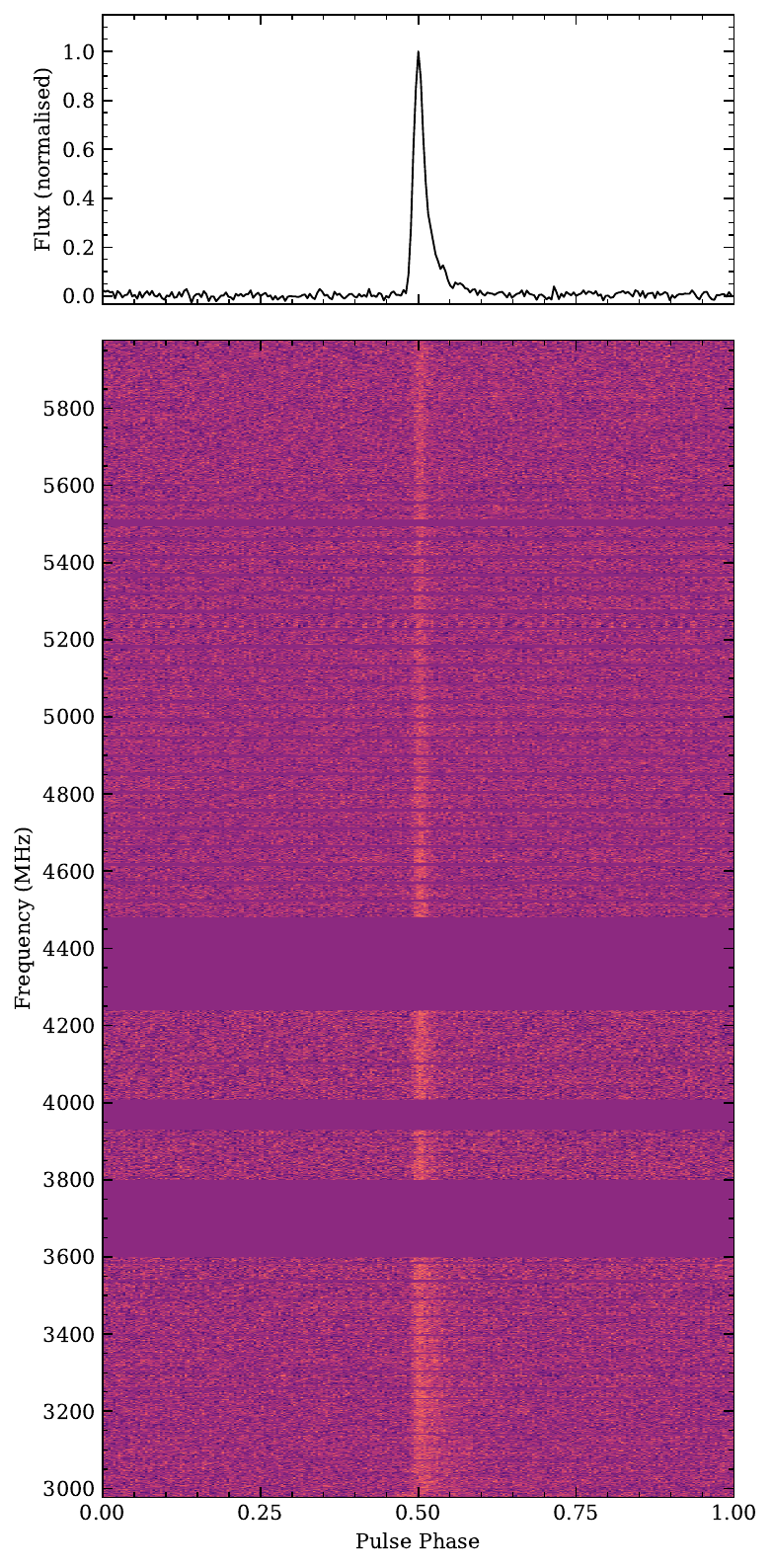}
    \caption{Integrated pulse profile (\textit{top}) and frequency vs phase plot (\textit{bottom}) for a 53-minute observation of J1742$-$2918 with the UBB receiver across a bandwidth of 3750\,MHz. Removed frequency channels are due to RFI and roll-off at the edges of the sub-bands.}
    \label{fig:eff-ubb}
\end{figure}

\begin{figure}
    \centering
    \includegraphics[width=1\linewidth]{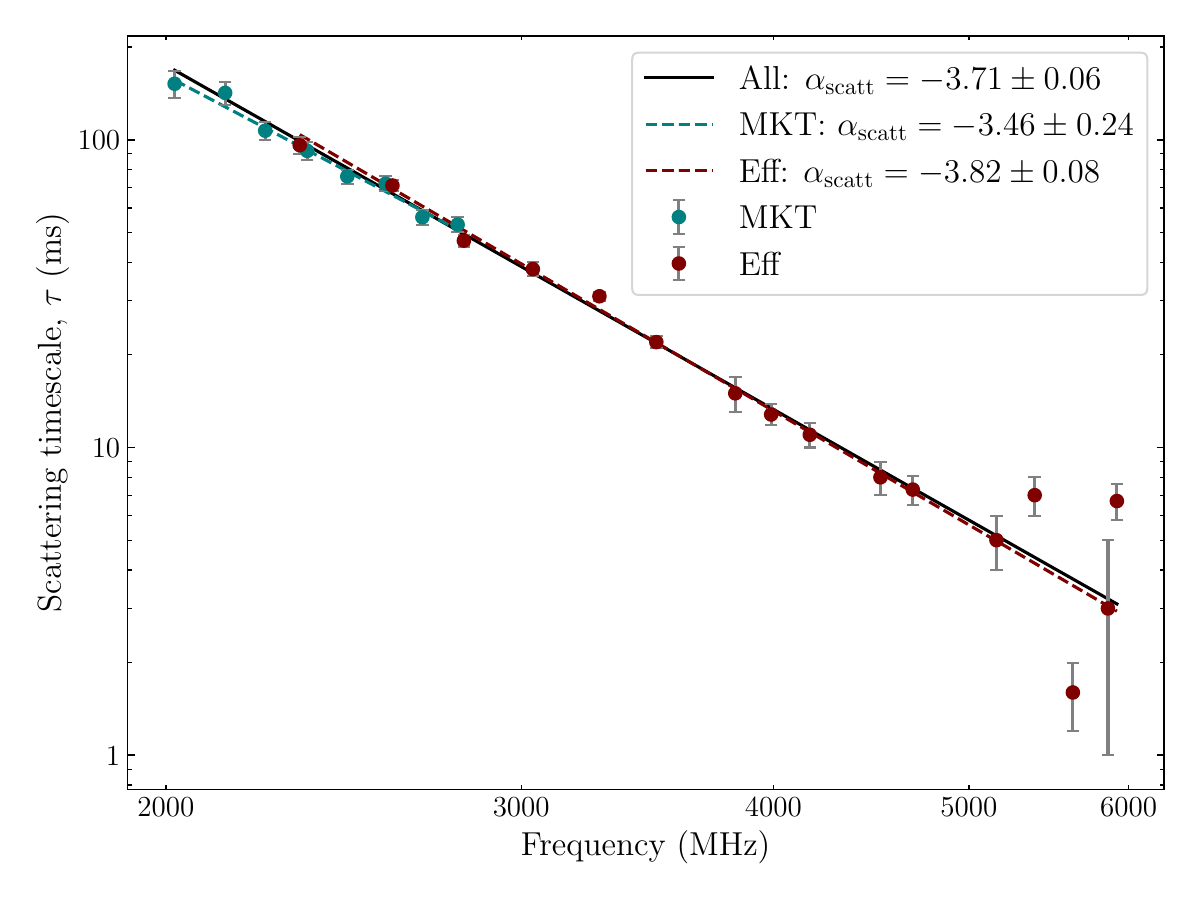}
    \caption{Frequency vs. scattering timescale ($\tau$) for J1742$-$2918, including the MeerKAT (green) and Effelsberg UBB (maroon) measurements. A power-law fit is overplotted for each individual dataset (dashed green and red lines) and for the combined  (black solid line) dataset.}
    \label{fig:spec_index}
\end{figure}

Despite its relatively low DM of 530\,pc\,cm$^{-3}$, J1742$-$2918 is extremely scatter-broadened.  Using our 2.4~GHz MeerKAT data, we measure a pulse broadening timescale at 2.4~GHz of $\tau_{2.4\rm{GHz}} = 92 \pm 6$\,ms (see Figure \ref{Fig:Scattering} for the fit). Fitting $\tau$ as a function of frequency yields a scattering index $\alpha_{\rm scatt} = -3.46 \pm 0.2$.  Additionally, we obtained director's discretionary time on the 100 m Effelsberg telescope to follow up this pulsar with the Ultra Broad Band (UBB) receiver, which operates from 1.3 to 6\,GHz.
We recorded 53 minutes of coherently de-dispersed search mode data at a DM of 530\,$\rm pc\, cm^{-3}$ with a time resolution of 131.92\,$\mu$s and 12384 frequency channels. The data were folded at the topocentric period of the pulsar and reduced using standard techniques to obtain the detection in Figure \ref{fig:eff-ubb}. The emission at higher frequencies reveals the intrinsic profile, which can be sufficiently approximated by a single Gaussian pulse profile, bolstering the confidence in our scattering estimates that employ the same assumptions. We performed the same scattering analysis with the Effelsberg data and find the scattering index to be $-3.82\pm0.08$, which is consistent with our measurement using the MeerKAT data.  A combined fit of the MeerKAT and Effelsberg scattering times from 2.02\,GHz to 5.86\,GHz is shown in Figure \ref{fig:spec_index}, where $\alpha_{\rm scatt} = -3.71\pm0.06$. This scattering index suggests that the scattering occurs at multiple screens rather than a simple thin screen (where $\alpha = -4$), consistent with pulsars that are highly dispersed and scattered more than expected \citep{2001ApJ...562L.157L}.

Scaling the observed 2.4~GHz scattering time to 1~GHz using $\tau_{\rm sc} \propto \nu^{-3.71}$ gives $\tau_{\rm sc, 1} \approx 2400$\,ms, which is nearly twice as large as the scattering seen towards the GC magnetar J1745$-$2900 \citep[$\tau_{\rm sc,1} = 1300 \pm 200$\,ms;][]{2014ApJ...780L...3S}. This enormous scattering time is the clear reason why J1742$-$2918 had not been discovered in previous $\approx\! 1.5$\,GHz pulsar searches despite being relatively bright. It also shows that very high scattering is not restricted to the innermost regions around Sgr~A* and can extend outwards to separations of at least $\Delta \theta_{\rm GC} = 0\fdg8$, although the strength of scattering need not be uniform.  

\begin{figure}[ht]
   \centering
   \includegraphics[width=\columnwidth]{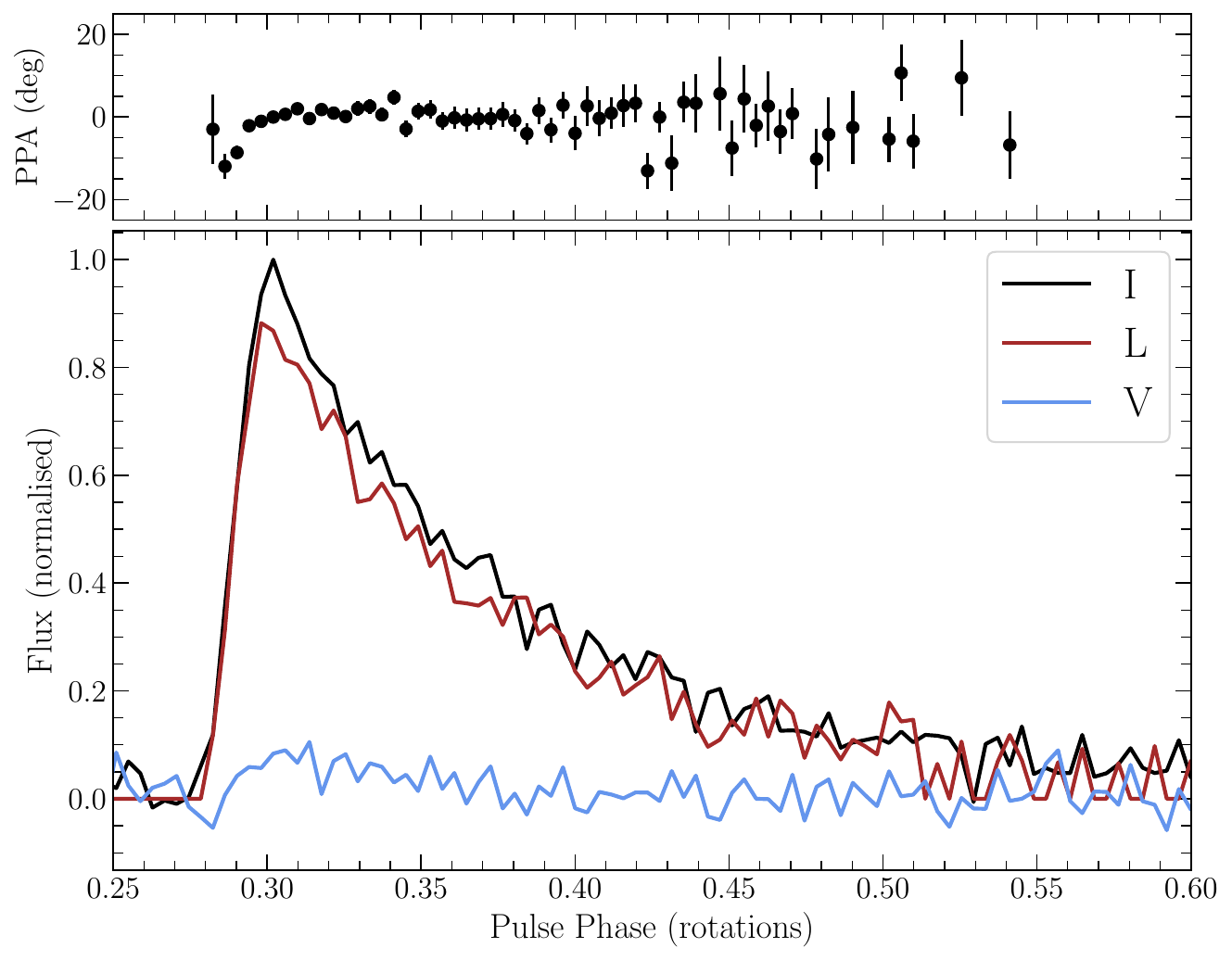}
      \caption{RM-corrected pulse profile of J1742$-$2918 in total intensity (black) 
               and linear (red) and circular (blue) polarisation.  The 
               upper panel shows the observed PPA 
               for pulse phases where the linearly polarised flux is detected 
               at ${\rm S/N} > 3$.}
   \label{Fig:pol_prof}
\end{figure}

Despite being strongly scatter-broadened, J1742$-$2918 exhibits a high degree of  linear polarisation.  Figure~\ref{Fig:pol_prof} shows the polarisation profile after correcting for RM. The pulsar has a linear polarisation fraction of $\approx$90\% and shows only relatively small variations in the PPA along the profile.  To maintain this high degree of polarisation after scattering, the intrinsic un-scattered profile should be narrow, with only small changes in PPA.  While we do not have the intrinsic PPA available, the higher frequency profile in Figure~\ref{fig:eff-ubb} is indeed much narrower. 

Since J1742$-$2918 is bright and highly linearly polarised, we can precisely measure the RM.  Using the \texttt{rmfit} routine from \texttt{PSRCHIVE}, we searched a range of RMs to determine which maximises the linear polarisation fraction of the pulse profile, finding ${\rm RM}_{\rm p} = -1533 \pm 2~{\rm rad~m}^{-2}$.  Since the phase-averaged source also has significant linear polarisation, we could measure the RM in the image domain using RM Synthesis. The image domain RM is ${\rm RM}_{\rm im} = -1535 \pm 2~{\rm rad~m}^{-2}$, which agrees with the time-domain measurement. We could compare this RM to nearby measurements from diffuse polarised radio emission in the GCL.  \citet{Law+2011} observed a portion of the GCL ($359\fdg2 \leq \ell \leq 0\fdg2$, $+0\fdg1 \leq b \leq +0\fdg8$) with the VLA at 4.8~GHz and made a map of RMs with a resolution of $125\arcsec$.  The general trend over the full latitude range was decreasing RM from the eastern edge ($\ell \approx 0\fdg2$, ${\rm RM} \approx +300~{\rm rad~m}^{-2}$) to the western edge ($\ell \approx 359\fdg3$, ${\rm RM} \approx -1000~{\rm rad~m}^{-2}$) of the GCL.  The closest $125\arcsec$ pixel to J1742$-$2918 has ${\rm RM} \approx -1200~{\rm rad~m}^{-2}$, not too different from the pulsar.  This could be a coincidence or could suggest that the pulsar and GCL are seen mostly through the same Faraday screen.

Finally, there is a known correlation between high linear polarisation fraction and high spin-down luminosity, $\dot{E}$ \citep{Johnston+2018, Posselt+2023}, so it is possible that J1742$-$2918 could be a very energetic pulsar. Using independently measured periods from the APSUSE localisation and PTUSE follow-up observations, we set an upper limit to the spin-down of $\dot{P} < 3.9 \times 10^{-12}$\,s\,s$^{-1}$, which corresponds to an upper limit on the spin-down luminosity of $\dot{E} < 1.4 \times 10^{37}~{\rm erg~s}^{-1}$. Future observations with a phase-connected timing solution will allow us to measure the spin-down luminosity.

We searched for a high-energy counterpart to J1742$-$2918 in $\gamma$-rays using the fourth \textit{Fermi} Large Area Telescope catalogue \citep{2020ApJS..247...33A} and in X-rays with the fifth XMM-Newton serendipitous source catalogue\footnote{\url{http://xmmssc.irap.omp.eu/Catalogue/5XMM-DR15/5XMM_DR15.html}} (Webb, Traulsen et al., \textit{in prep}). We find no $\gamma$-ray source, but we do find an X-ray point source, 5XMM J174207.9-291844, coincident with the position of the pulsar. The unabsorbed $0.2-12$~keV flux of this source is $F_X = (3.5 \pm 0.9) \times 10^{-14}~{\rm erg~cm^{-2}~s^{-1}}$, which corresponds to a luminosity of $L_X =(2.1 \pm 0.5) (d/{\rm 7~kpc})^2 \times 10^{32}~{\rm erg~s^{-1}}$ for the NE2025 distance estimate of 7~kpc.  Future work with a phase-connected timing solution will determine if any high-energy emission is pulsed.

\subsection{Our discoveries in the context of previous GC region searches}

Despite many overlapping surveys such as the Parkes Multibeam Pulsar Survey \citep{2001MNRAS.328...17M}, the High Time Resolution Universe Pulsar Survey \citep{2010MNRAS.409..619K}, the Swinburne intermediate-latitude pulsar survey \citep{2001MNRAS.326..358E}, the Parkes Southern Pulsar Survey \citep{1996MNRAS.279.1235M}, and a 6.5 GHz Multibeam Pulsar Survey with the Parkes telescope
\citep{2011MNRAS.411.1575B}, we have discovered six pulsars within 1.2 degrees of the GC, increasing the known population of pulsars in this region by $40\%$. This raises the question: Why were they not discovered earlier?

The increased search sensitivity is primarily a consequence of MeerKAT's large collecting area, interferometric beam-forming, and S-band receivers. The collecting area provides high raw sensitivity, while beam-forming delivers high angular resolution without a corresponding loss in survey speed. Observing at S-band balances the reduced scattering at higher frequencies against the lower flux densities expected from steep pulsar spectra. Finally, subtraction of the incoherent beam suppresses non-astrophysical red noise in the time series, improving sensitivity to pulsars whose spin periods overlap with the characteristic timescales of these fluctuations.

Five out of the 14 known pulsars in the field were re-detected, including the MSP PSR~J1744$-$2946 \citep{2024ApJ...967L..16L}. Two of the eight missed pulsars lie below our sensitivity threshold, while the remaining six are likely missed due to loss in sensitivity between beams and/or known variability in their emission -- as reported for PSR~J1747$-$2958 \citep{2015MNRAS.450.2922N} and PSR~J1746$-$2829 \citep{2024MNRAS.527.3208W}. 

Figure~\ref{Fig:sensitivity2} shows the survey sensitivity for different scattering timescales. This, in combination with the properties of the discoveries, indicates that scattering remains a dominant limitation at low spin periods ($<200$\,ms) even at S-band frequencies. The sensitivity of a periodicity search for isolated pulsars will be affected by the pulse broadening caused by scattering, the intra-channel DM smearing, and the intrinsic pulse width of the pulsar. In this plot, we fix the pulse duty cycle ($\delta = W/P$) to be $\delta = 0.03$. The scattering time dominates the shape of the curve, with DM smearing only accounting for the separation for $P_{\rm spin} \lesssim 5~{\rm ms}$.

Even for the lowest scattering timescale shown in Figure~\ref{Fig:sensitivity2} 
($\tau_{\rm sc,1~GHz} = 100~{\rm ms}$, $\tau_{\rm sc,2.4~GHz} = 3~{\rm ms}$), 
only about 2\% of all known pulsars with $P_{\rm spin} \leq 10~{\rm ms}$ would 
be detectable by our survey in a periodicity search.  However, at least 7\% 
would be detectable as point sources in total intensity images, highlighting the potential of complementary image domain search strategies.

Indeed, PSR~J1742$-$2918 was detected as a radio point source long before it was determined to be a pulsar.  It is clearly seen in the MeerKAT GC L-band mosaic of \citet{2022ApJ...925..165H} and was even detected in VLA observations at 1.4 and 4.8~GHz from 2004 \citep{Law+2008}. The difficulty, of course, is determining which point source is a pulsar candidate. Since pulsar emission is highly polarised (in linear and, in some cases, circular polarisation), full-Stokes imaging is a potentially powerful tool for identifying high-quality pulsar candidates from radio point sources. 

\begin{figure*}[!t]
   \centering
    \includegraphics[width=1\linewidth]{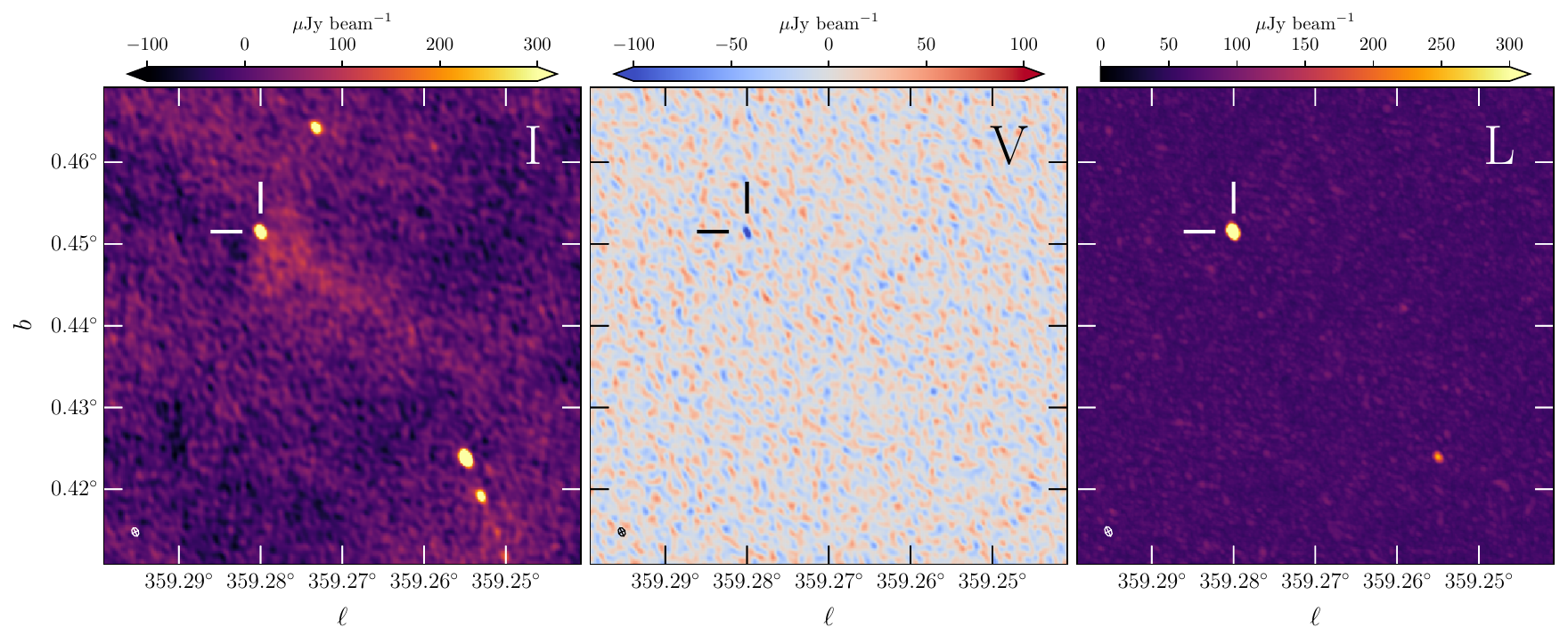}
    \caption{MMGPS-S images of a $3\farcm5 \times 3\farcm5$ region around 
             PSR~J1742$-$2918 at 2.4~GHz in total intensity (\textit{left}), 
             circular polarisation (\textit{middle}), and linear polarised 
             intensity (\textit{right}). The pulsar (indicated by two lines) 
             is clearly seen as both a circularly and linearly polarised 
             point source. The synthesised beam is shown in the bottom-left corner of each plot.}
    \label{fig:ILV}
\end{figure*}

We clearly see PSR~J1742$-$2918 in maps of both the linear and circular polarised intensity (Figure~\ref{fig:ILV}). Had these images been made before a time-domain detection of this pulsar, it would have been classified as a pulsar candidate and targeted with deep time-domain observations at a range of observing frequencies. Following this example, we will search our imaging data for pulsar candidates that may have been missed due to scattering or orbital modulation.

\section{Conclusion}\label{section:conclusions}
In summary, we have discovered six pulsars in the GC region, representing initial steps towards uncovering a GC pulsar population with the MeerKAT telescope. Long-term timing will enable the measurement of the spin-down, proper motions, and positions of all the discoveries. This will inform future surveys of the gaps in the observed pulsar population in the GC and enable a more tailored search.

The observed scattering supports the notion that the GC region cannot be modelled by a single thin screen or ellipsoid exponential \citep[as included in the NE2001 and NE2025 models; ]{Cordes+2002,2025MNRAS.540.2112O}, but is rather much more spatially complex and patchy. Sight lines in general vary drastically in scattering, even when they are hundreds of pc away from the GC. Therefore, additional lines of sight like those provided here are important for improving future electron density models. 

Scattering timescales for all discoveries are higher than expected from empirical relations. PSR~J1742$-$2918 is three orders of magnitude larger than these predictions, one of the most scattered pulsars to date, and indicates foreground scattering from a possible H\,{\sc ii} region. Although unclear if this H\,{\sc ii} region is the GCL, PSR~J1742$-$2918's scattering and polarisation properties can be used in future to study the complex structures along the line of sight. Future very long baseline interferometric observations of J1742$-$2918 may enable measurements of its angular scattering disk and place constraints on the distance to the source and scattering material, an important implication for the GCL.

The sensitivity attainable at S-band with the MeerKAT telescope revealed a previously hidden population of pulsars, even in a region of sky that has been surveyed many times before. Each new detection provides constraints on the ISM and its complex structure, which are key to understanding the paucity of pulsars in the inner GC. The discoveries suggest that observations at 2.4~GHz strike a good compromise between deleterious scattering (at low frequencies) and low flux densities due to a steep negative spectral index (at high frequencies), at least for non-MSPs. Observations planned with the MMGPS-Sgr~A* sub-survey (I.~Rammala-Zitha et al., in prep, a 200\,hr dedicated survey centred on Sgr~A*) and the upcoming Square Kilometre Array at Band 5 will be sensitive to bright MSPs in the region \citep{2024arXiv240604022S}.

\begin{acknowledgements}
We thank the anonymous referee for the helpful comments and suggestions.
The MeerKAT telescope is operated by the South African Radio Astronomy Observatory, which is a facility of the National Research Foundation, an agency of the Department of Science and Innovation. SARAO acknowledges the ongoing advice and calibration of GPS systems by the National Metrology Institute of South Africa (NMISA) and the time space reference systems department of the
Paris Observatory. This work has made use of the ``MPIfR S-band receiver system'' designed, constructed and maintained by funding of the MPI für Radioastronomie and the Max-Planck-Society. PTUSE was developed with support from the Australian SKA Office and Swinburne University of Technology. The FBFUSE and APSUSE backends were funded by the Max Planck Society. V.~V.~K, R.~S., D.~B, R.~W, V.~B acknowledge financial support from the European Research
Council (ERC) Starting Grant “COMPACT” (Grant Agreement No. 101078094). MCiB has been funded by the INAF Large Grant 2022 “GCjewels” (P.I. Andrea Possenti), approved with the Presidential Decree 30/2022. A.B. gratefully acknowledges the financial support provided by the German Federal Ministry of Research, Technology and Space (BMFTR) in the framework of the Knowledge creates perspectives for the region!, for the project StStG – DZA – Aufbauphase: Deutsches Zentrum für Astrophysik, Großforschungszentrum in der sächsischen Lausitz: Aufbauphase 2026, grant number 03WSP1746. 
\end{acknowledgements}

\bibliographystyle{bibtex/aa}

\bibliography{Biblio.bib}

\begin{appendix}
\onecolumn

\section{Observations and discovery properties}\label{Appendix:B}
Table \ref{Tab:observations} summarises the observational setup for the follow-up APSUSE and PTUSE observations. For each pulsar, we list the observation date, total duration, sampling time, number of polarisations, number of beams, and the highest detected S/N. All observations were taken at a central frequency of 2.4~GHz with a total bandwidth of 875~MHz. In Table \ref{Tab:Discovery_props} we present the discovery properties and follow-up results.

\begin{table*}[!ht]
	\centering
	\caption{List of parameters for the follow-up MeerKAT PTUSE and APSUSE pointings. S/N ratios quoted for the APSUSE observations are from \texttt{PulsarX's psrfold_fil routine}, and S/N ratios quoted for the PTUSE observations are from \texttt{PSRCHIVE's pdmp} routine  \citep{2012AR&T....9..237V}.}
	\label{Tab:observations}
         \begin{tabular}{llllllll}
     	\hline
    Pulsar name & Backend & Date & Observation & T$_{\rm samp}$ & N$_{\rm beam}$ & Type & S/N \\
     &  & (MJD) & length (s)& $\mu$s & &  &  \\  
    \hline
            \multicolumn{8}{c}{Epoch 1} \\
    \hline
        J1742$-$2918 & APSUSE & 61027.4980 & 1200 & 149.79&64 &I & 141.25\\
        J1743$-$2756 & APSUSE &61017.460&1200  &149.79 &64 &I& 20.18\\
        
        J1743$-$2817 & APSUSE & 61017.475 & 1200 &149.79 &64 &I & 32.11\\
        
        J1743$-$2819 & APSUSE & 61017.489 & 1200 &149.79 &64 &I & 25.64 \\
        J1744$-$3004 & APSUSE & 61017.447 & 1200 &149.79 &64 &I & 41.73\\
        J1745$-$3001 & APSUSE & 61017.419 & 1200 &149.79 &64 &I & 95.22\\
        \hline
        \multicolumn{8}{c}{Epoch 2} \\
        \hline
        J1742$-$2918& PTUSE& 61110.171 & 300 & 74.9&1 & IQUV &93.69\\
      
        J1743$-$2756& PTUSE& 61117.204 & 1200 &74.9 &1 &IQUV& 16.68\\
        J1743$-$2817 & PTUSE& 61117.213 & 420 &74.9 &1 &IQUV& 18.86\\
        J1743$-$2819 & PTUSE& 61117.223 & 1200 & 74.9&1 &IQUV &30.82 \\
        J1744$-$3004& PTUSE& 61110.1784 & 300 & 74.9&1&IQUV&33.58\\
        J1745$-$3001 & PTUSE& 61110.175 & 300 &74.9 &1 &IQUV& 50.09\\
        \hline
          \end{tabular}
\end{table*}

\section{Localisation}\label{section:loc}
The following figures show beam tilings for the discovery and follow-up MeerKAT APSUSE observations. 

\begin{figure*}[!htb]
   \centering
   \includegraphics[width=0.3\linewidth]{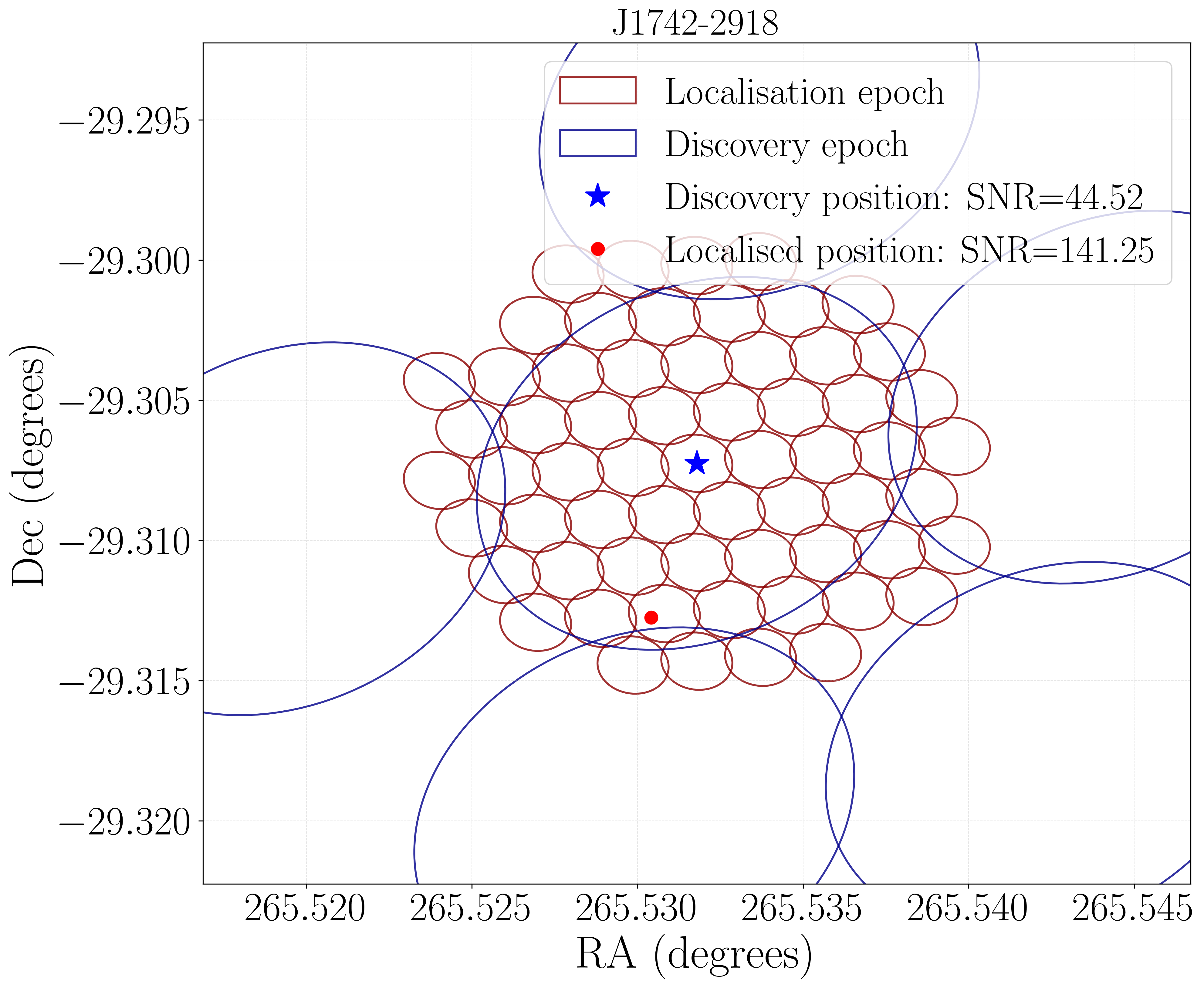}
    \includegraphics[width=0.3\linewidth]{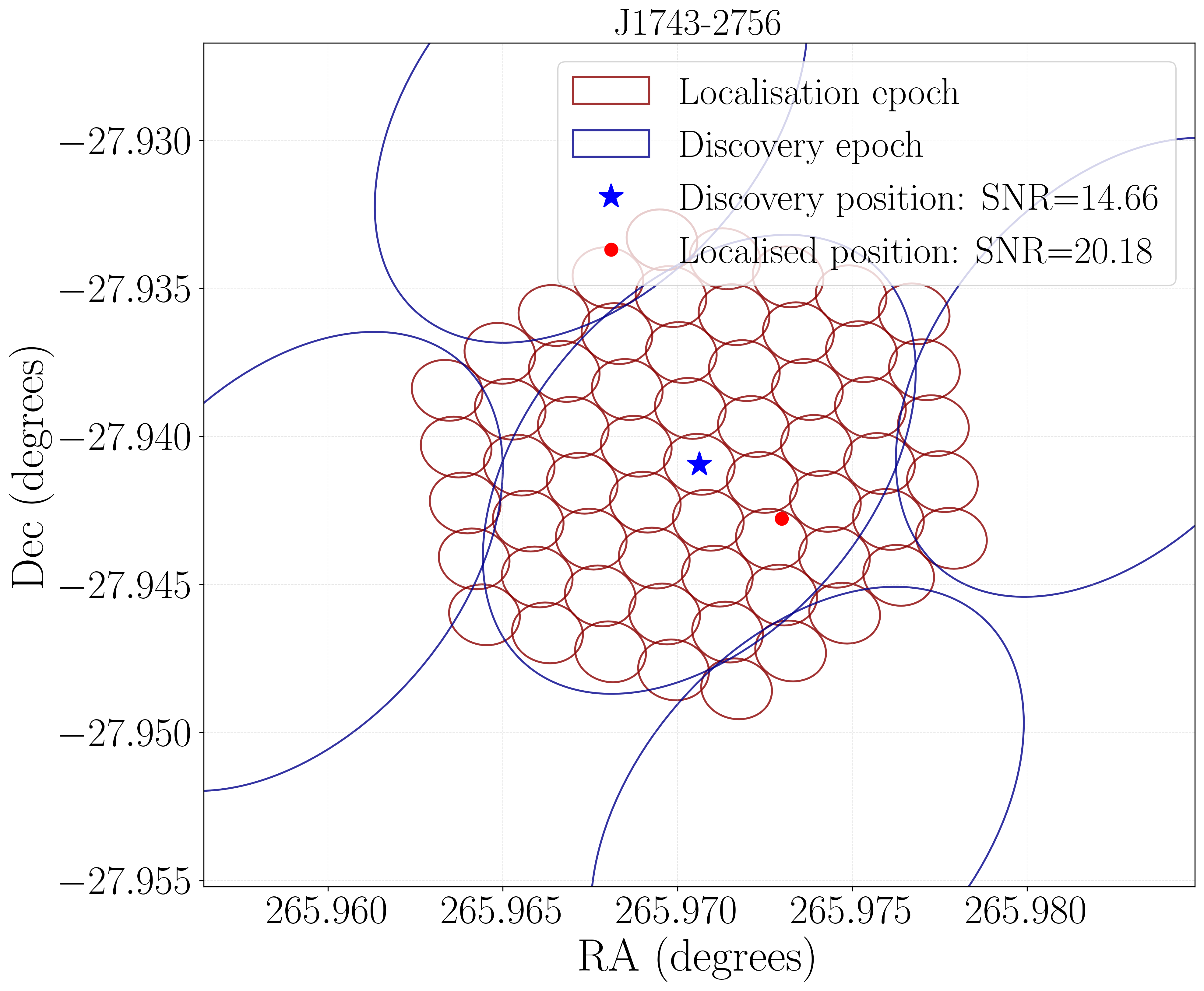}
    \includegraphics[width=0.3\linewidth]{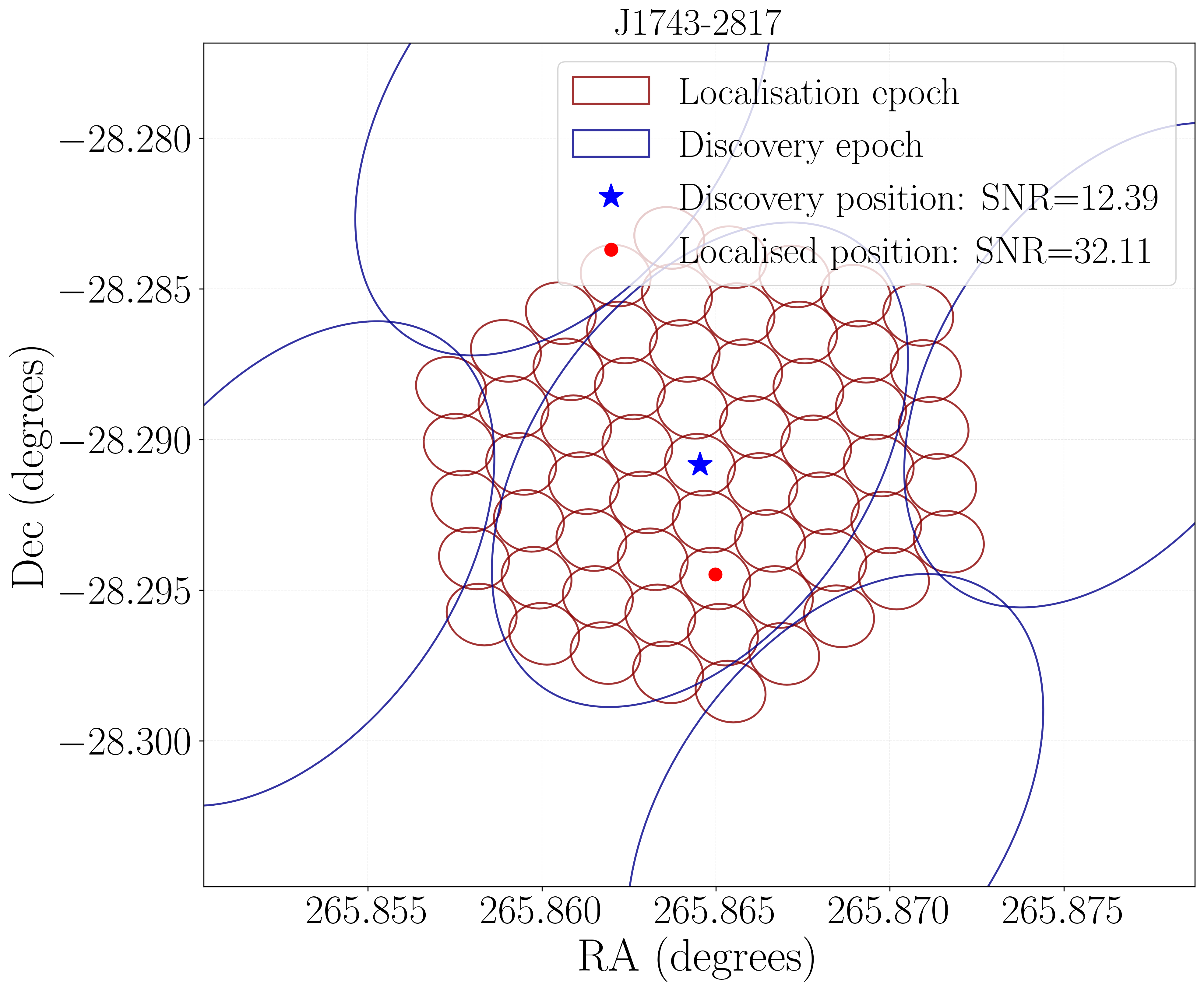}
    \includegraphics[width=0.3\linewidth]{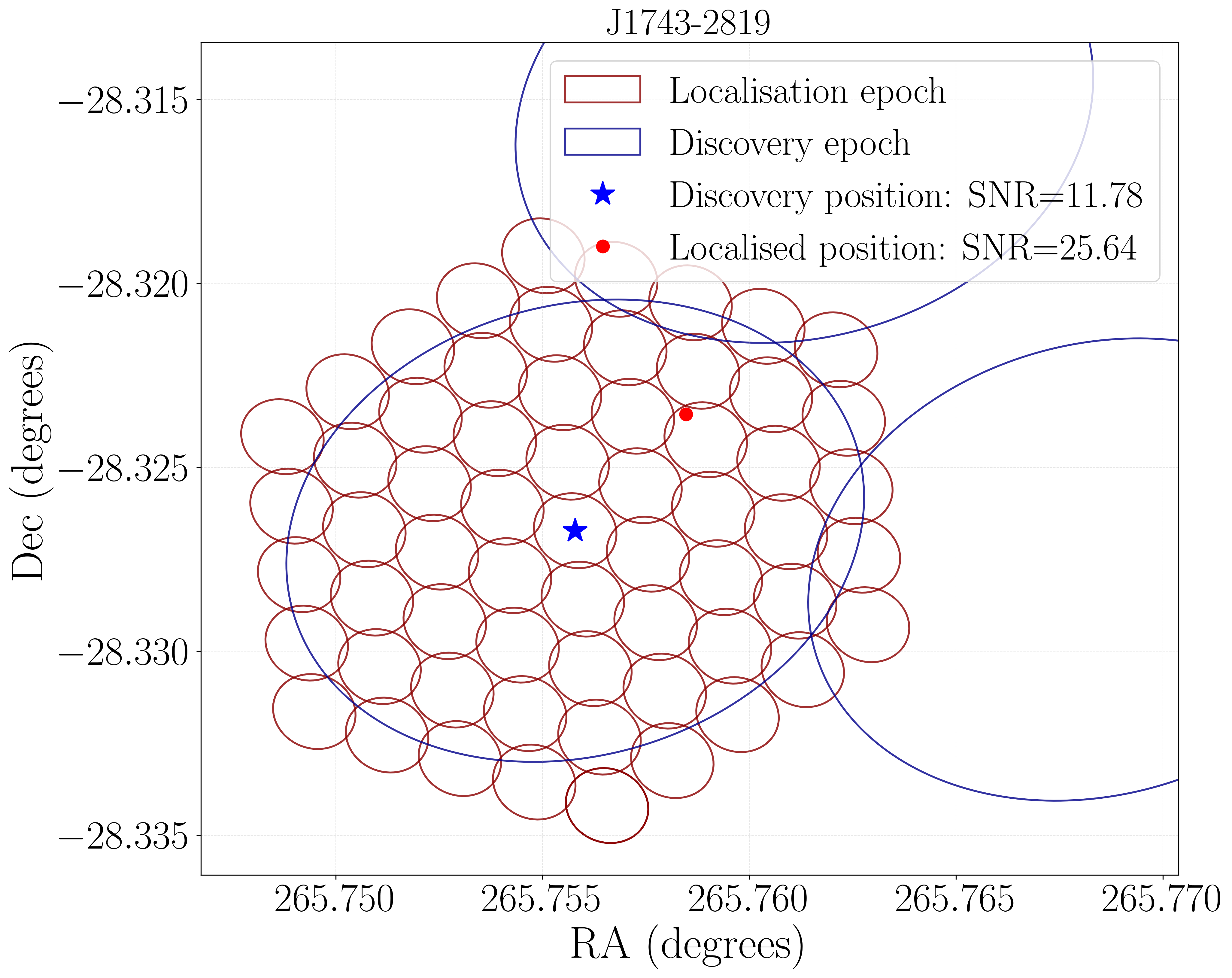}
    \includegraphics[width=0.3\linewidth]{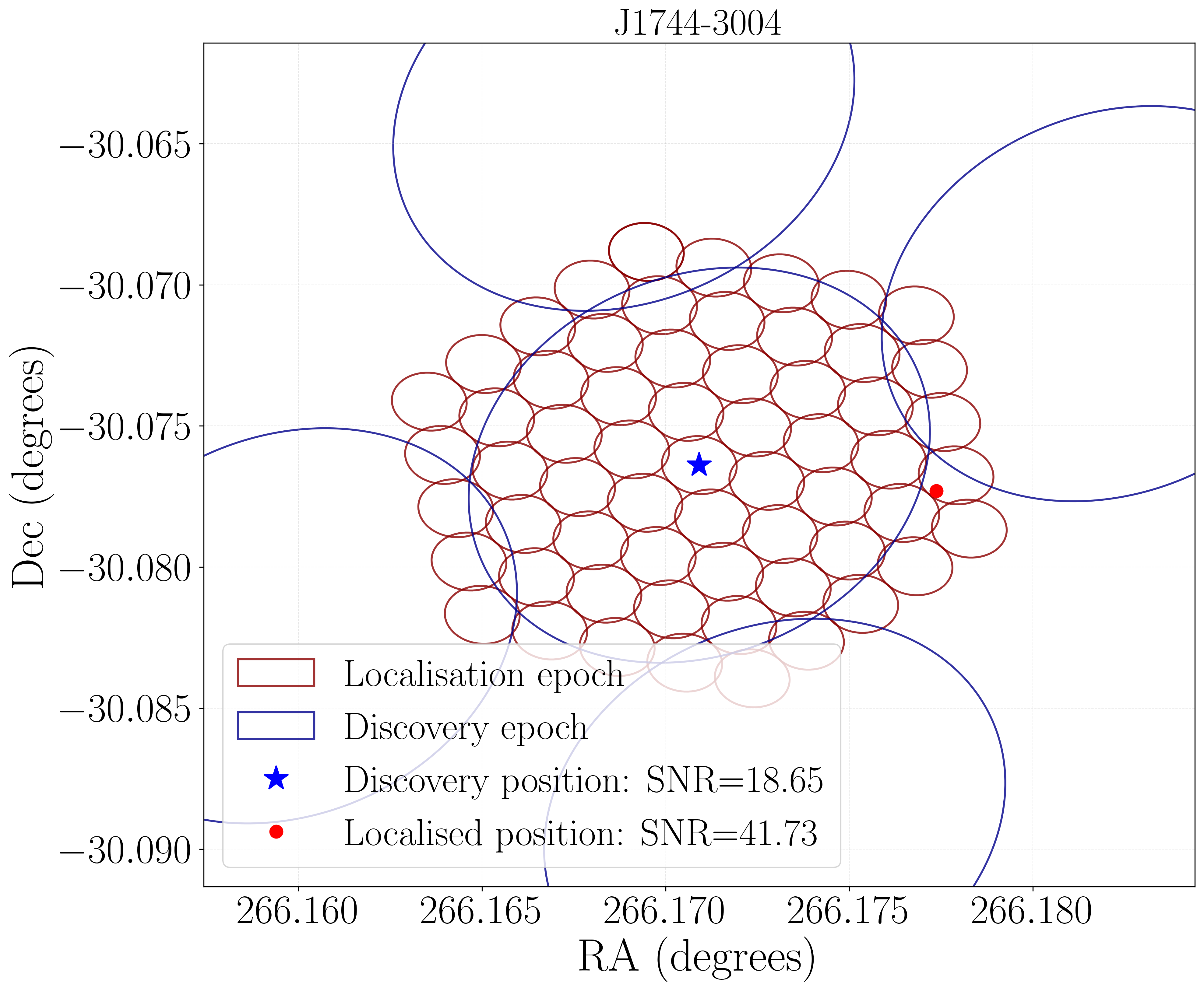}    \includegraphics[width=0.3\linewidth]{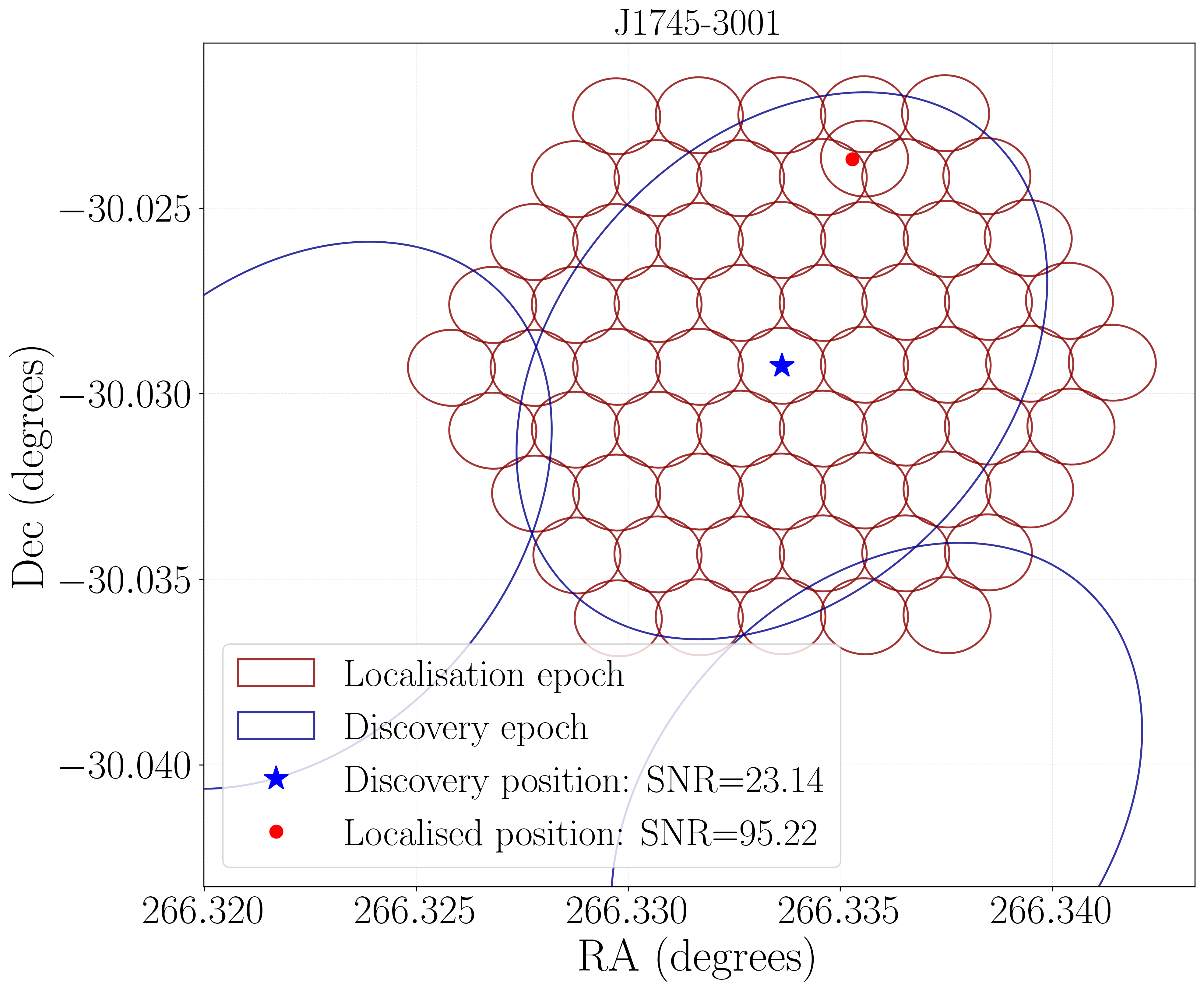}
      \caption{Coherent beam tilings of the discovery and follow-up observations for each of the pulsars. Discovery tilings are shown as blue ellipses with a 50\% overlap, and follow-up tilings are shown as red ellipses with a 70\% overlap. The blue and red stars represent the discovery and \texttt{SeeKAT} localised positions, respectively.}
         \label{Fig:Beam_plots}
\end{figure*}

\section{Scattering analyses}\label{section:scatter}
The scattering fits for four of the six pulsars are shown below, with significant scattering observed for J1742$-$2918 and J1744$-$3004. Upper limits are derived for the remaining two pulsars (J1743$-$2756 and J1743$-$2817) for the pulse widths. All scattering measurements are shown on the $\tau-\mathrm{DM}$ plot in Figure \ref{Fig:Tau_dm} as maroon points.

\begin{figure}[h!]
   \centering
   \includegraphics[width=0.35\columnwidth]{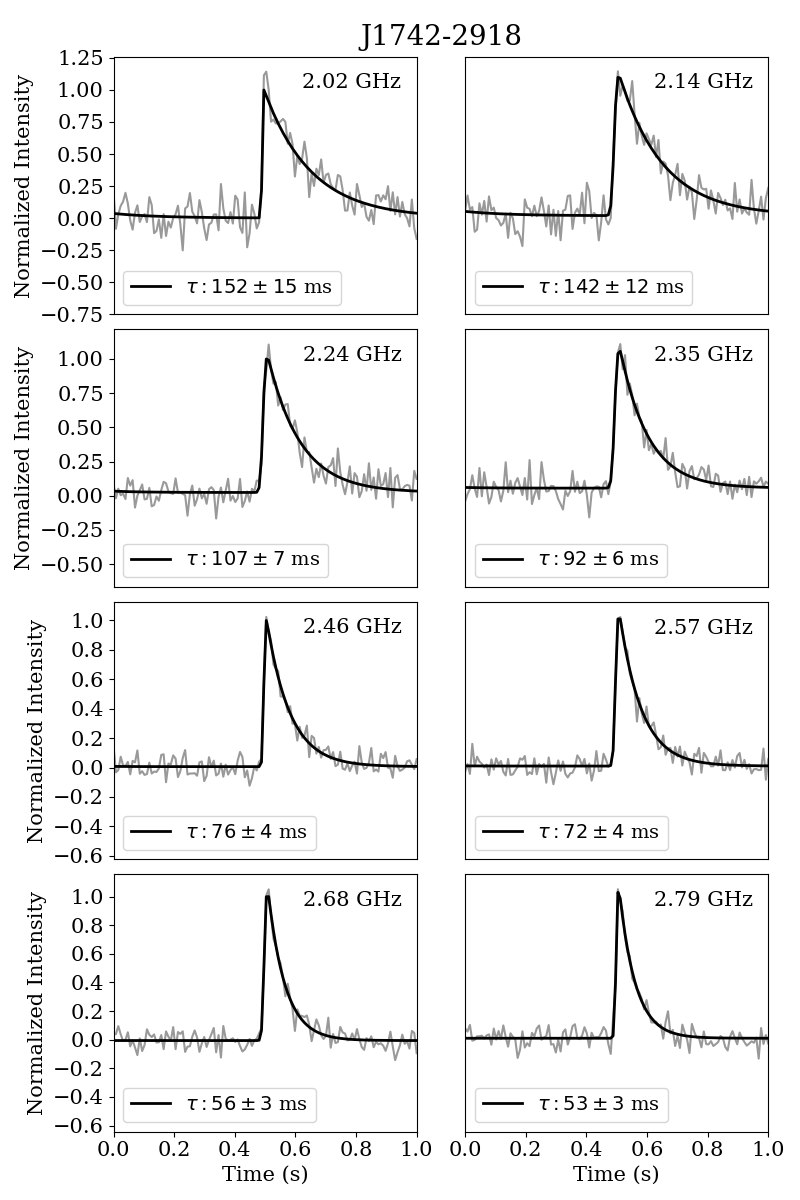}
   \includegraphics[width=0.35\columnwidth]{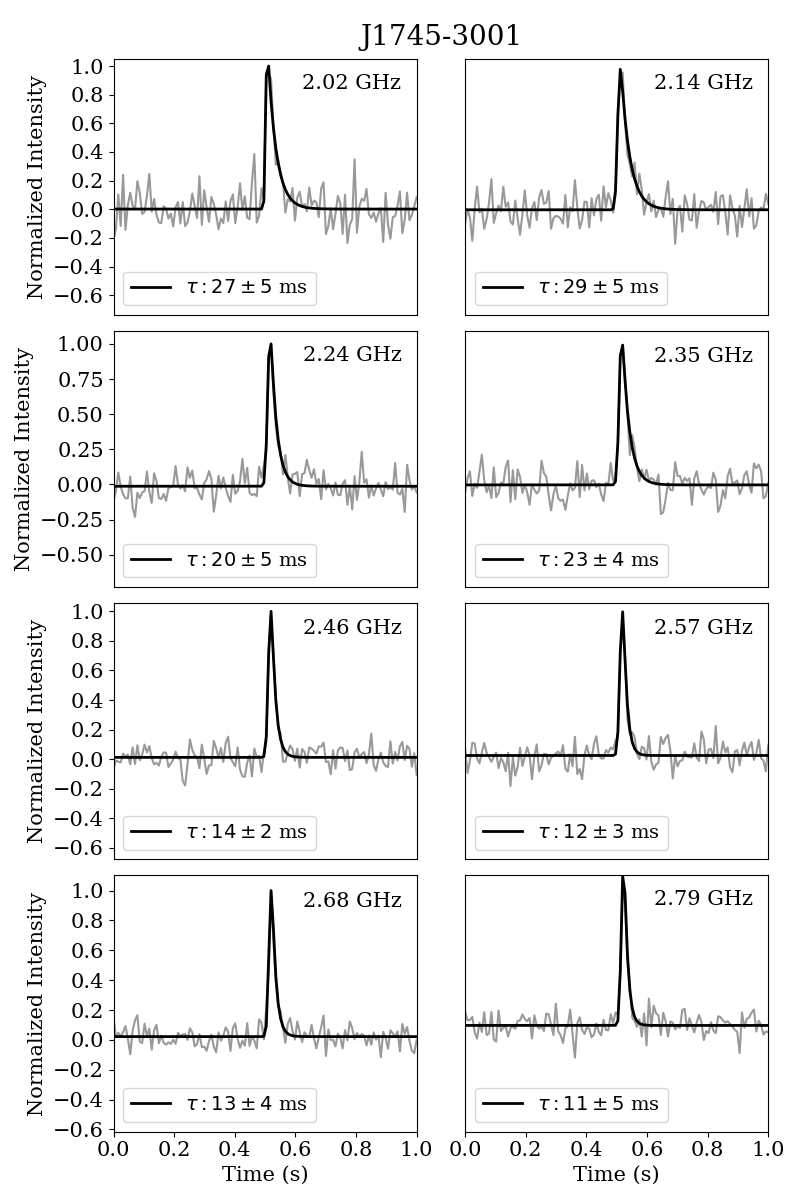}
   \includegraphics[width=0.35\columnwidth]{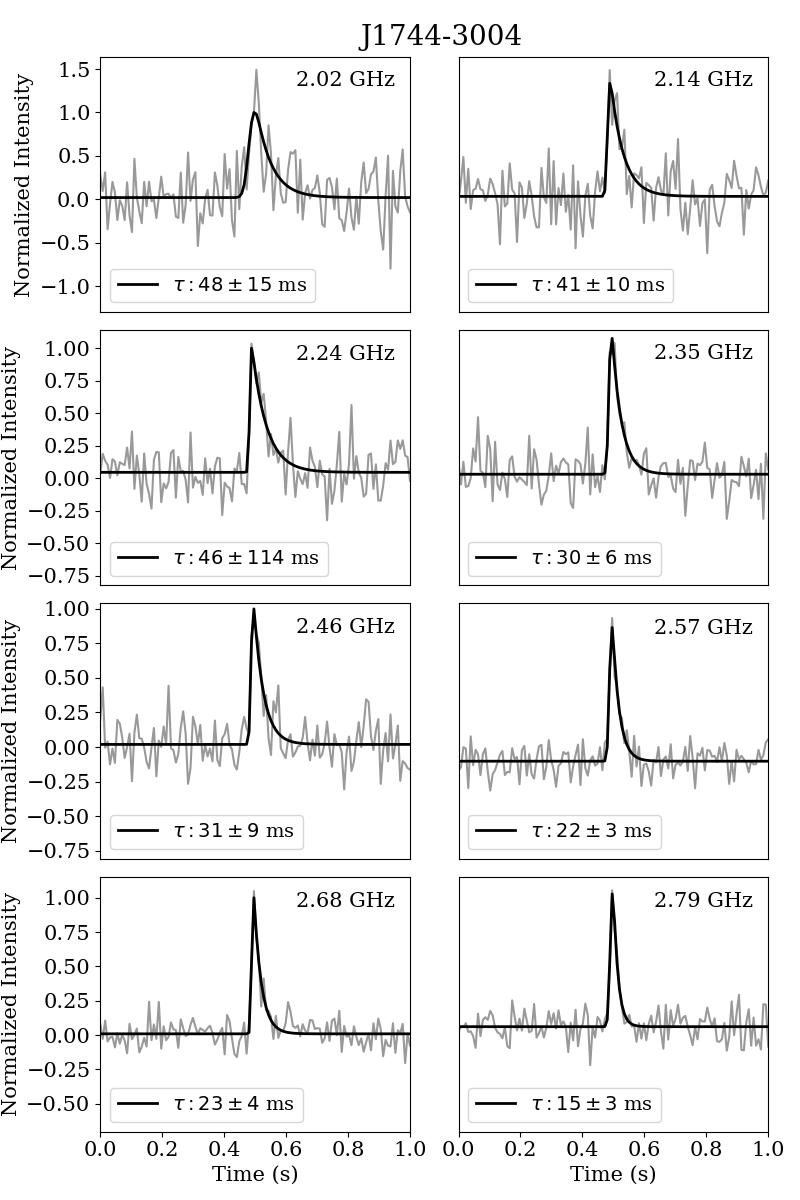}
   \includegraphics[width=0.35\columnwidth]{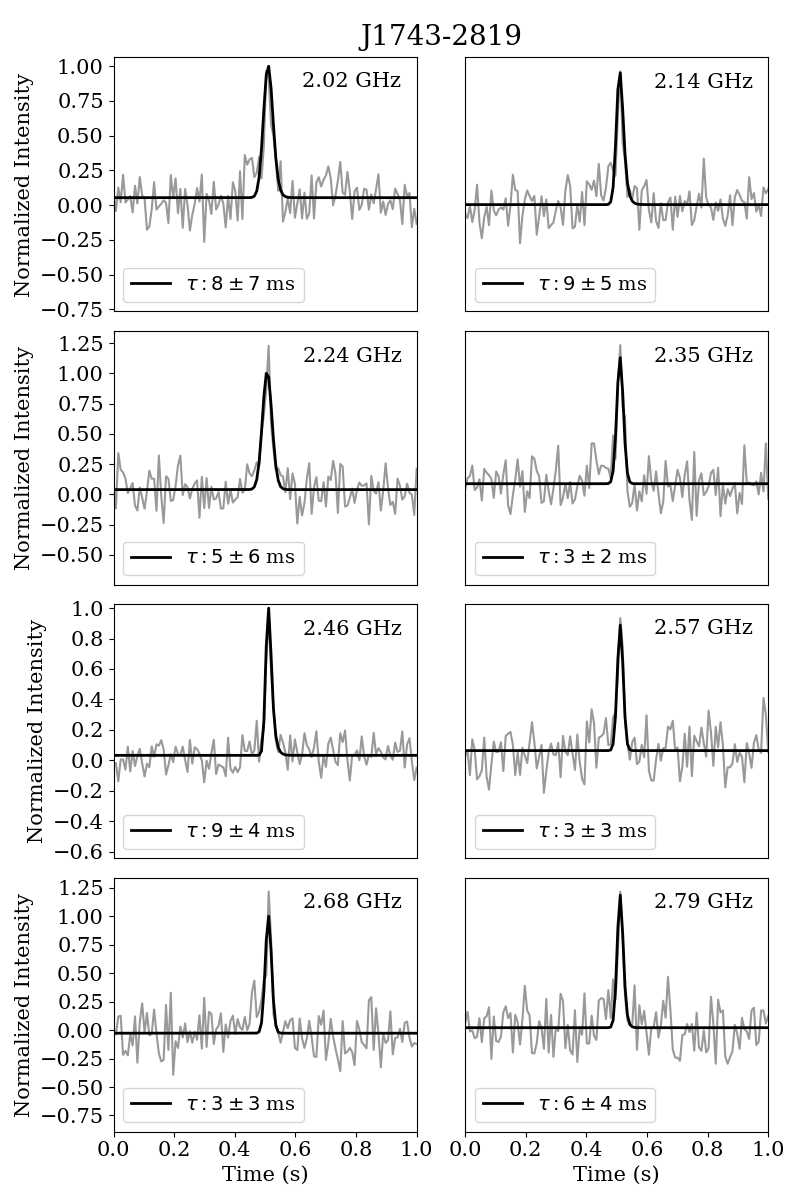}
      \caption{Pulse profiles of significantly scattered pulsars. Observed profiles are plotted in grey and split into 8 channels. The best-fit model lines are overplotted in black with the estimated scattering times for each channel overlaid. Frequencies are ordered from lowest to highest, from left to right and top to bottom.}
         \label{Fig:Scattering}
\end{figure}

\begin{figure}[h!]
   \centering
   \includegraphics[width=0.5\columnwidth]{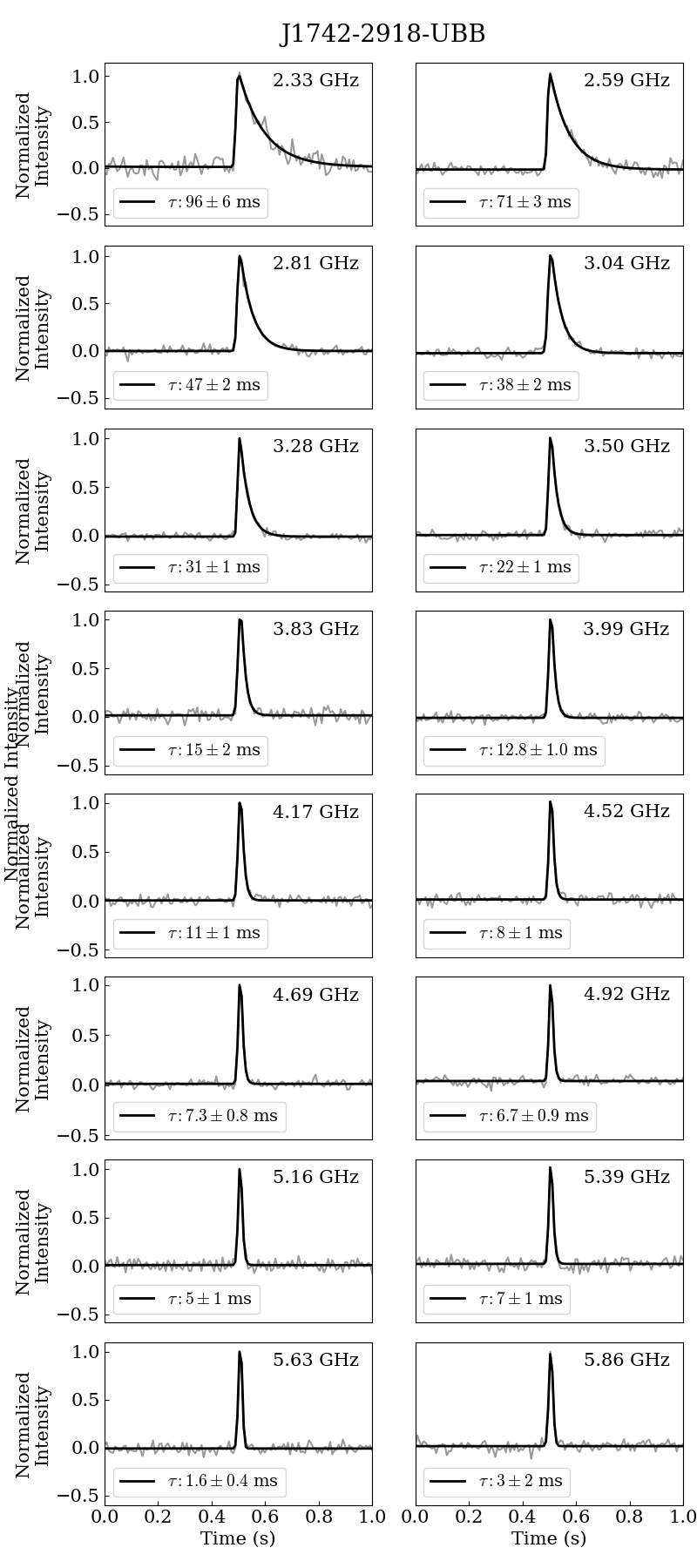}
      \caption{Pulse profiles per channel of J1742$-$2918 with the Effelsberg UBB data. Observed profiles are plotted in grey and split into 16 channels. The best-fit model lines are overplotted in black, with the estimated scattering times for each channel overlaid. Frequencies are ordered from lowest to highest, from left to right and top to bottom.}
         \label{Fig:Scattering_2}
\end{figure}

\end{appendix}
\end{document}